\documentclass[5p,times]{elsarticle}

\usepackage{graphicx}
\usepackage{amsmath,amssymb}
\usepackage{booktabs}
\usepackage{xcolor}
\usepackage{siunitx}
\usepackage{placeins}
\usepackage{tabularx}
\usepackage[hidelinks]{hyperref}
\usepackage{orcidlink}
\usepackage{array}
\graphicspath{{./}}

\newcommand{\geant}{Geant4}

\journal{Nuclear Instruments and Methods in Physics Research A}

\begin{document}

\begin{frontmatter}

\title{MAGI v1.0: Fast multi-stage Monte Carlo particle simulations via a conditional variational autoencoder}

\author[oar,iaps,ssdc,tv]{Francesco Monastra\corref{cor}\orcidlink{0009-0007-1675-6223}}
\makeatletter\@eadauthor={Francesco Monastra}\makeatother
\ead{francesco.monastra@inaf.it}
\author[ssdc]{Marco Pietrosanto\orcidlink{0000-0001-5129-6065}}
\author[oacn]{Giuseppe Angora\orcidlink{0000-0002-0316-6562}}
\author[oacn,infn]{Stefano Cavuoti\orcidlink{0000-0002-3787-4196}}
\author[ssdc]{Francesco Fenu\orcidlink{0000-0002-0313-8852}}
\author[iaps]{Simone Lotti\orcidlink{0000-0002-3088-1561}}
\author[oar,ssdc]{Matteo Perri\orcidlink{0000-0003-3613-4409}}
\cortext[cor]{Corresponding author.}

\affiliation[oar]{organization={INAF, Osservatorio Astronomico di Roma},
            addressline={Via Frascati 33},
            postcode={I-00078},
            city={Monte Porzio Catone},
            country={Italy}}

\affiliation[iaps]{organization={INAF, Istituto di Astrofisica e Planetologia Spaziali},
            addressline={Via del Fosso del Cavaliere 100},
            postcode={I-00133},
            city={Rome},
            country={Italy}}

\affiliation[ssdc]{organization={ASI, Space Science Data Center},
            addressline={Via del Politecnico snc},
            postcode={I-00133},
            city={Rome},
            country={Italy}}

\affiliation[tv]{organization={Dipartimento di Fisica, Università di Roma Tor Vergata},
            addressline={Via della Ricerca Scientifica 1},
            postcode={I-00133},
            city={Rome},
            country={Italy}}

\affiliation[oacn]{organization={INAF, Osservatorio Astronomico di Capodimonte},
            addressline={Salita Moiariello 16},
            postcode={I-80131},
            city={Naples},
            country={Italy}}

\affiliation[infn]{organization={INFN, Unit of Naples},
            addressline={Via Cinthia 6},
            postcode={I-80126},
            city={Naples},
            country={Italy}}

\begin{abstract}
Monte Carlo simulation time of the particle induced background in high-energy detectors
is heavily dominated by transporting primary particles far from the sensitive volumes.
This computational ballast limits achievable statistics and recurs at every
design iteration. Recording and resampling particles on a smaller boundary surface
mitigates the cost, yet a finite recorded sample caps the statistical gain and
introduces correlations and biases upon reuse. We present MAGI (Multivariate Autoencoder
for particle Generative Inference), an open-source conditional variational
autoencoder (cVAE) in its v1.0 release that learns the joint distribution of
species, energy, position, and direction of particles crossing a spherical
surface in a \geant{} mass model. MAGI then generates crossings that are injected
into the inner geometry to remove the need for repeated outer transport. Energy is
modeled as a gated mixture of a rational-quadratic spline-flow continuum and
line components at fixed energies, paired with a learned conditional coupling
flow as the latent prior. Across multi-stage benchmarks spanning different
fluxes and geometries, v1.0.0 achieves detector-level closures of
$R=1.00\pm0.01$ and $R=1.01\pm0.02$ in standard regimes, statistical
amplifications from $145$ to \num{12175}, and single-simulation speed-ups from
$2.0$ to $247$ (with net speed-ups reaching up to $190$ at $10^3$ times the
training exposure). In more demanding regimes, we observe a $7\,\%$ deficit
for decay-chain models (within $95\,\%$ confidence intervals) and a pooled
excess of $10\,\%$ and $7\,\%$ across two detector channels, tracing these limitations to
prior--posterior mismatch, conditional independence of crossings from the same
primary, position--direction coupling, and initialisation variance that guide
future architectural developments.
\end{abstract}


\end{frontmatter}

\section{Introduction}\label{sec:intro}
Predicting the particle background of a low-background detector typically relies
on Monte Carlo simulations. \geant{}
\cite{Agostinelli2003Geant4,Allison2006Geant4,Allison2016Geant4} is widely used
for this purpose, transporting incident particles (e.g., galactic cosmic rays,
solar particles, or environmental radioactivity in a laboratory) through a
detailed mass model of the spacecraft, shielding, or experimental hall, and
recording what reaches the sensitive volume. These estimates guide the design
of the instrument, surrounding volumes, and passive or active shields,
particularly when background requirements are tight. For the X-IFU on board
\emph{NewAthena}, the particle-background requirement is
$8\times10^{-3}$\,cts\,s$^{-1}$\,cm$^{-2}$\,keV$^{-1}$ in the
$2$--$12$\,keV band \cite{Barret2023XIFU, Lotti2021XIFUBackground}, whereas a solar axion-like
particle (ALP) search requires less than
$10^{-7}$\,cts\,s$^{-1}$\,cm$^{-2}$\,keV$^{-1}$, compared with
$2.2\times10^{-4}$ measured on a laboratory demonstrator
\cite{Vaccaro2023}. In both cases, the simulation must resolve a residual signal
several orders of magnitude below the primary flux.

This is precisely the regime where full transport becomes most expensive. Only a
small fraction of the particles entering the mass model reaches the
detector, and the sensitive volume subtends a small solid angle deep inside the
geometry, so most of the computing time is spent tracking particles that never
contribute to the signal. Furthermore, the same computational cost returns at
every design iteration.

This tool aims to remove the outer transport from such
simulations by learning the particle phase space on a surface enclosing the
detector with a generative model and then resampling it. The same model supports two
workflows. First, a single simulation can be accelerated in two stages: the
full transport stops once the surface has recorded enough crossings to constrain
their distribution, and additional statistics are generated by resampling and
transporting new crossings through the interior only. Second, the crossings from
one outer simulation can drive several inner simulations that differ only
within the enclosed volume. We present MAGI (Multivariate Autoencoder for particle Generative
Inference), a conditional variational autoencoder (cVAE) developed for this
task in its v1.0.0 release (along with the v1.0.1 maintenance patch). This paper documents the first public release
of MAGI and establishes its baseline architecture and validation, while
subsequent releases and major extensions are left to future work. We
validate it both at the phase-space level and at the detector level, where
the primary goal is to reproduce the expected energy depositions of a full
simulation, with initial results for part of this study reported at
ML4ASTRO3 \cite{Monastra2026ML4ASTRO3}.

Section~\ref{sec:idea} introduces the surface-source approach and the challenges
a generative model must address. Section~\ref{sec:magi} details the stage-by-stage
construction of MAGI. Sections~\ref{sec:validation} and~\ref{sec:results}
present the validation setups and results, and Section~\ref{sec:discussion}
discusses the limitations of the current release, which guide the architecture of
the next version as well as ongoing maintenance and updates.

\section{Surface sources: concept and challenges}\label{sec:idea}
\subsection{Multi-stage simulation setup}\label{sec:cut}
We developed a new \geant{} class, \verb|MultiVerseBall|, representing a sphere that acts as a massless scoring surface and can be inserted
anywhere into a mass model, via macro commands, to record crossings without perturbing particle transport. In
a first stage, the external flux is transported through the full geometry, and
each particle entering the sphere is recorded as
\begin{equation}\label{eq:crossing}
\big(\,s,\;E,\;\mathbf{x},\;\hat{\mathbf{v}}\,\big),
\end{equation}
where $s$ is the particle species, $E$ is the kinetic energy, $\mathbf{x}$ is
the crossing position, and $\hat{\mathbf{v}}$ is the unit direction vector. The class can also record the species, energy, and track
identifier of the primary particle responsible for each crossing. A second
stage then transports the crossings through the inner geometry alone. The two
stages are linked by the crossing efficiency
\begin{equation}\label{eq:chi}
\chi=\frac{N_{\mathrm{crossings}}}{N_{\mathrm{primaries}}},
\end{equation}
measured during the first stage, which maps any number of second-stage
crossings back to an equivalent number of primaries and hence to an event rate.
This allows to coherently scale simulation time in the second stage.

\subsection{Generative approach in context}\label{sec:learned}
A recorded surface source is a finite sample, hence reusing it caps the achievable
statistics, and repeated runs from the same sample introduce correlations. 
Both limitations disappear if the crossing distribution is modeled and resampled.
Kernel density estimation has been applied to this problem in KDSource
\cite{Schmidt2022KDSource}, which constructs a resampleable surface source and
couples multi-stage Monte Carlo runs via the MCPL format
\cite{Kittelmann2017MCPL}. However, a per-species kernel estimate retains
training information by construction, leading to file sizes comparable to the training dataset size, and lacks a natural metric for bounded variables on a spherical
surface. By contrast, a conditional generative model can represent the species
mixture, the multi-decade energy spectrum of each species, and the correlations
among all phase-space variables within a compact network of few MBs.

Deep generative models are well established as surrogates for calorimeter
showers, the main computational bottleneck in collider simulations. Generative
adversarial networks first achieved practical fidelity
\cite{Paganini2018CaloGAN,Giannelli2023CaloShowerGAN}, normalizing flows later
provided exact likelihoods and improved tail modeling
\cite{Krause2021CaloFlow}, and such surrogates are now part of the ATLAS
fast-simulation workflow \cite{ATLAS2024PhotonShower,Hashemi2024Review}. Yet a
calorimeter surrogate is conditioned on an incoming particle of known species
and energy, whereas a surface-source surrogate has no single incident primary to
condition on and must instead reproduce the species mixture, each species'
spectrum, the surface position and direction, and all correlations among them.

\subsection{Implementation challenges}\label{sec:problems}
A generative crossing model is useful only if transporting its output through the
inner geometry reproduces the detector response of the real crossings. This
requirement entails five challenges, each addressed by a specific element of
Section~\ref{sec:magi}:
\begin{itemize}
  \item \textbf{Species mixture.} The crossing population mixes various particle types, such as photons,
        electrons, positrons, muons, and hadrons, with distinct spectra, and the
        detector response depends on their relative abundances as well as on each
        individual spectrum.
  \item \textbf{Two energy scales.} The continuum spans many OoM, while
        mono-energetic fluorescence and annihilation lines sit atop it and
        require dedicated treatment and much higher resolution.
  \item \textbf{Bounded geometry.} Positions and directions on a sphere lie on
        bounded domains, and a model that places probability mass outside these
        bounds can degrade accuracy or produce uninjectable crossings.
  \item \textbf{Joint correlations.} Downstream transport depends on
        correlations across energy, position, and direction that accurate
        one--dimensional marginals alone do not guarantee.
  \item \textbf{End-to-end validation.} Phase-space metrics alone cannot
        predict detector response, so generated crossings must be transported
        through the inner mass model and validated at the detector level.
\end{itemize}

\section{Construction of MAGI}\label{sec:magi}
\subsection{Overview of the pipeline}\label{sec:pipeline}
MAGI operates across five stages that map directly to the modules of the
released Python package: \emph{recording} of crossings and of $\chi$
(Eq.~\ref{eq:chi}) in an initial \geant{} run; \emph{preprocessing} into one
logarithmic energy variable and four geometric variables per particle
(Section~\ref{sec:prep}); \emph{training} of the cVAE and refitting of its
prior (Section~\ref{sec:train}); \emph{generation} of new crossings on the
sphere in the reference frame of the original mass model
(Section~\ref{sec:gen}); and \emph{injection}, in which a second \geant{} run
reads the generated crossings through a companion primary generator and
transports them through the inner geometry alone.

\subsection{Recording and preprocessing}\label{sec:prep}
From $(\mathbf{x},\hat{\mathbf{v}})$ we construct four geometric variables: the
polar cosine $u_r$ and azimuth $\phi_r$ of the crossing position relative to
the center of the sphere, and the polar cosine $u_v$ and azimuth $\phi_v$ of
the momentum direction, expressed in the global frame (while an alternative
local frame aligned with the inward normal is also available and used in
dedicated tests, as in Section~\ref{sec:res-athena}). Kinetic energy enters as
$y=\log_{10}(E/\mathrm{MeV})$, and the conditioning vector $\mathbf{c}$ encodes
the one--hot particle species. Only particles entering the sphere are retained,
because outgoing particles move away from the detector and would dilute the
detector rate per generated crossing through $\chi$. In the
primary-conditioned mode, the species and energy of the primary particle are
appended to $\mathbf{c}$.

Each geometric variable is passed through an independent quantile
transformation onto a Gaussian target distribution, fitted on the training
set. After this mapping, each geometric target is approximately Gaussian and
unbounded, allowing a single univariate Gaussian head format to model all four
variables while mapping every sampled value back into the physical domain upon
inversion. Energy is not quantile-transformed, because a quantile mapping would
distort the narrow line structure handled by the energy head. The fitted
transformers are saved with the model and inverted during generation.

Each training crossing is also assigned a zone label $\zeta$, equal to the
index of the line window containing its energy or zero for the continuum. This
label supervises the energy gate and conditions the prior. Line energies are
drawn from the atomic data library used by the \geant{} physics list (EADL
\cite{Perkins1991EADL} in our setups) and can be refined with a built-in
utility that extrapolates candidate lines against the crossing spectra. The
number of lines therefore depends on the source, the mass model, and the chosen
selection thresholds.

\subsection{Architecture}\label{sec:arch}

\begin{figure*}[t]
  \centering
  \includegraphics[width=0.9\linewidth]{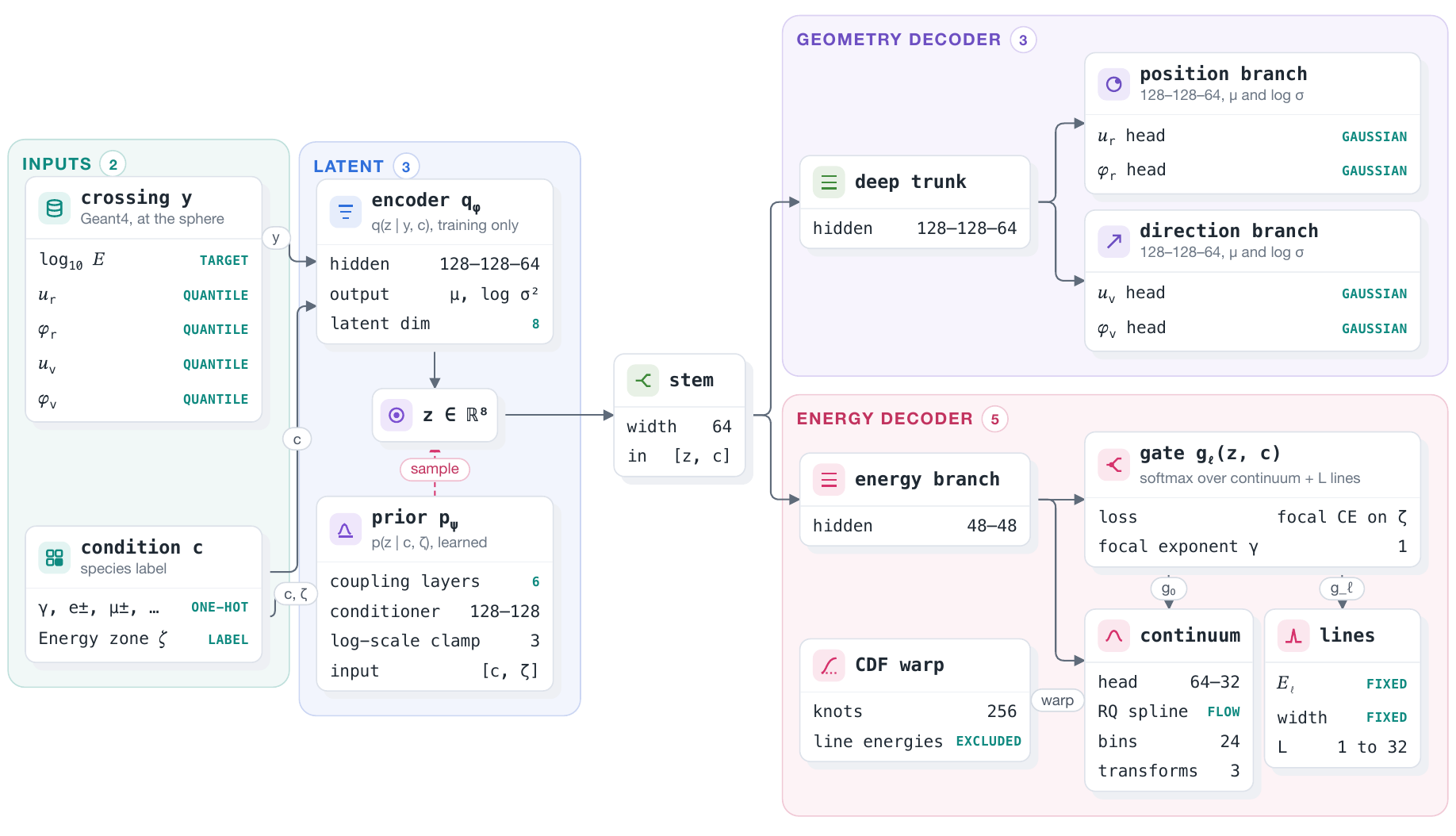}
  \caption{Architecture of the released model (v1.0.0), with layer widths set
  from the checkpoint configuration. The encoder is used only during training;
  at generation time, latent codes are drawn from the learned conditional prior
  conditioned on $[\mathbf{c},\zeta]$. The decoder stem feeds a geometry
  decoder, consisting of position and direction branches with Gaussian heads
  for the quantile-transformed variables, and an energy decoder, where a
  supervised gate selects between a rational-quadratic spline-flow continuum
  and line components at fixed positions and widths.}
  \label{fig:arch}
\end{figure*}

The network architecture is schematically illustrated in Fig.~\ref{fig:arch}, while
Table~\ref{tab:arch} summarises the layers of the released model. All dense
layers use LeakyReLU activations without normalisation or dropout.

\begin{table}[!htbp]
  \centering
  \caption{Layers of the released model. All
  hidden layers are dense with LeakyReLU (slope $0.03$--$0.05$).}
  \label{tab:arch}
  \footnotesize
    \begin{tabularx}{\columnwidth}{@{}>{\raggedright\arraybackslash}p{0.25\columnwidth}>{\raggedright\arraybackslash}p{0.27\columnwidth}>{\raggedright\arraybackslash}X@{}}
    \toprule
    Block & Hidden layers & Output \\
    \midrule
    Encoder $q_\varphi(\mathbf{z}|\mathbf{y},\mathbf{c})$
        & 128--128--64 & $\boldsymbol{\mu}$, $\log\boldsymbol{\sigma}^2$ ($d=8$) \\
    Prior $p_\psi(\mathbf{z}|\mathbf{c},\zeta)$
        & 6 couplings, conditioner 128--128 & shift, log-scale (clamp $3$) \\
    Decoder stem & 64 & shared features \\
    Energy branch & 48--48 & features of the energy head \\
    Continuum head & 64--32, conditioner 64
        & RQ spline flow, 3 transforms, 24 bins \\
    Warp $W(y)$ & fixed, 256 knots & $y\to w$ (not trained) \\
    Lines and gate & fixed $\mathcal{N}(y_\ell,\sigma_\ell)$
        & $L+1$ gate logits \\
    Deep trunk & 128--128--64 & features of the geometry branches \\
    Position, direction branches & 128--128--64 each
        & $\mu$, $\log\sigma\in[-6,1.5]$ for $u_r,\phi_r$ and $u_v,\phi_v$ \\
    \addlinespace
    Optimisation & \multicolumn{2}{>{\raggedright\arraybackslash}X}{Adam $2\times10^{-4}$, 40 epochs, batch 4096, $\beta=0.2$, early stopping 8, plateau 6} \\
    \bottomrule
  \end{tabularx}
\end{table}

\paragraph{Conditional VAE}
Let $\mathbf{y}=(y,u_r^{q},u_v^{q},\phi_r^{q},\phi_v^{q})$ denote the target
vector, where the superscript $q$ indicates the quantile-transformed geometric
variables. A Gaussian encoder $q_\varphi(\mathbf{z}\,|\,\mathbf{y},\mathbf{c})$
predicts the mean and log-variance of a $d$-dimensional latent vector
$\mathbf{z}$, sampled via the reparameterisation trick
\cite{Kingma2014VAE,Sohn2015CVAE}. The decoder
$p_\theta(\mathbf{y}\,|\,\mathbf{z},\mathbf{c})$ feeds $[\mathbf{z},\mathbf{c}]$
into a shared stem that branches into an energy branch and a deeper trunk
splitting into separate position and direction branches. A latent-variable
formulation is chosen because it produces all five variables in a single pass,
and because the output heads are conditionally independent given
$(\mathbf{z},\mathbf{c})$, the latent vector is the sole mechanism carrying
correlations between energy and geometry.

\paragraph{Gated line--continuum energy head}
A single unconstrained density could in principle model both a continuum and
narrow spectral lines, yet any smooth model flexible enough to resolve sharp
lines can also generate spurious peaks. MAGI therefore factorises the energy
density as a gated mixture,
\begin{equation}\label{eq:mixture}
    p_\theta(y\,|\,\mathbf{z},\mathbf{c})=
 g_0(\mathbf{z},\mathbf{c})\,p_{\mathrm{cont}}(y\,|\,\mathbf{z},\mathbf{c})
 +\sum_{\ell=1}^{L} g_\ell(\mathbf{z},\mathbf{c})\, 
   \mathcal{N}\!\big(y;\,y_\ell,\,\sigma_\ell^{2}\big), 
\end{equation}
with $\sum_{\ell=0}^{L} g_\ell = 1$, line centres $y_\ell$ at fixed energies and widths $\sigma_\ell$
tunable (set to the detector resolution in our configurations). Without
supervision, the gate is degenerate because an event can be assigned either to a
line component or to a sharply peaked continuum at similar likelihood. Using
the zone label $\zeta$, we resolve this degeneracy through a focal cross-entropy
loss on the gate logits \cite{Lin2017FocalLoss} with exponent $\gamma=1$; a
scan over $\gamma\ge 2$ degraded the spectrum monotonically because
over-weighting line events starved the continuum between them.

\paragraph{Continuum and energy warp}
The continuum component $p_{\mathrm{cont}}$ is parameterised by a monotonic
rational-quadratic spline flow
\cite{Durkan2019NeuralSplineFlows,Papamakarios2021Flows}, which is
analytically invertible and supports exact likelihood evaluation as well as
single-pass sampling. Because spline transformations act on a bounded interval
whereas energies span many OoM with highly non-uniform density, we
first apply a fixed preprocessing warp $w=W(y)$ constructed prior to training
from the training energies. Specifically, $W(y)$ is a monotone piecewise-linear
mapping across $K=256$ knots, mapping empirical quantiles $y_k$ at
probabilities $p_k$ to $w_k=\Phi^{-1}(p_k)$, where $\Phi$ is the standard
normal cumulative distribution function. This warp maps the training energy
distribution close to a standard normal, concentrates spline resolution where
events are dense, and leaves the learned flow to model conditional residuals.
Line energies must be excluded when fitting the warp so that exact atomic
energies do not create steps in the empirical CDF and artificial spikes in the
generated spectrum.

\paragraph{Learned conditional prior}
During training, the decoder receives latent vectors sampled from the
encoder, whose aggregate distribution over the training set differs from
$\mathcal{N}(\mathbf{0},\mathbf{I})$ and varies across conditioning inputs.
During generation, however, the decoder samples from the prior, so any region
of latent space rarely visited during training can produce mismatched
combinations of energy and direction. With a fixed standard-normal prior,
early models showed degrading generated spectra as training progressed, a
hallmark of prior--posterior mismatch. MAGI therefore replaces the fixed prior
with a learned conditional prior $p_\psi(\mathbf{z}\,|\,\mathbf{c},\zeta)$,
implemented as a stack of affine coupling layers \cite{Dinh2017RealNVP} in the
spirit of VampPrior \cite{Tomczak2018VampPrior}. Conditioning on both
species $\mathbf{c}$ and zone $\zeta$ reflects the fact that latent codes for
line and continuum events of the same species occupy distinct regions of latent
space.

\subsection{Training}\label{sec:train}
The network is trained end to end by minimising
\begin{equation}\label{eq:loss}
\begin{split}
\mathcal{L}={}&\mathbb{E}_{q_\varphi}\left[\,\ell_E(y)
   +\textstyle\sum_{g\in\mathcal{G}} \ell_g(y_g)\,\right] \\
 &+\beta\,D_{\mathrm{KL}}\!\left(q_\varphi(\mathbf{z}|\mathbf{y},\mathbf{c})
   \,\|\,p_\psi(\mathbf{z}|\mathbf{c},\zeta)\right)\\
 &+\mathcal{R}_\sigma+w_{\mathrm{aux}}\mathcal{R}_{\mathrm{gate}},
\end{split}
\end{equation}
with $w_{\mathrm{aux}}=2$. The first term is the negative log-likelihood of the
mixture in Eq.~\ref{eq:mixture}, evaluated via a single log-sum-exp over the
continuum and line components. The second term is the Gaussian negative
log-likelihood summed over the four geometric variables,
$\mathcal{G}=\{u_r,u_v,\phi_r,\phi_v\}$, with
$\ell_g=\tfrac12\big[(y_g-\mu_g)^2/\sigma_g^2+2\log\sigma_g\big]$. The third term
is the Kullback--Leibler divergence between the posterior and the learned prior,
estimated with a single Monte Carlo sample and weighted by $\beta=0.2$. For
$d=8$, trained models reach roughly $21$--$28$\,nats (about $3$\,nats per
dimension), which preserves an informative latent space without collapse.

The regulariser $\mathcal{R}_\sigma$ is a two-sided quadratic hinge on the
predicted log-width of each geometric head,
\begin{equation}\label{eq:sigreg}
\mathcal{R}_\sigma=\lambda_\sigma\sum_{g\in\mathcal{G}}
\mathbb{E}\Big[\big(\max(0,\ \log\sigma_g-\tau_+)\big)^2
+\big(\max(0,\ \tau_--\log\sigma_g)\big)^2\Big],
\end{equation}
with $\lambda_\sigma=10^{-3}$, $\tau_+=-2$ and $\tau_-=-4$. The upper hinge
prevents the network from inflating its variance instead of capturing structure
through the latent code. The lower hinge prevents $\sigma_g$ from collapsing
towards its clipping floor. The expectation runs over the batch, and
$\log\sigma_g$ is also clipped to $[-6,1.5]$.

The gate supervision term is a focal cross-entropy between the gate
probabilities $g_k(\mathbf{z},\mathbf{c})$ of Eq.~\ref{eq:mixture} and a soft
target built from the true energy $E$ alone,
\begin{equation}\label{eq:gate}
\mathcal{R}_{\mathrm{gate}}=-\sum_{k=0}^{L} t_k\,(1-g_k)^{\gamma}\log g_k,
\qquad \gamma=1,
\end{equation}
\begin{equation}\label{eq:gatetarget}
\begin{split}
t_0&=\frac{\epsilon}{\epsilon+\sum_{l}\omega_l},\\
t_k&=\frac{\omega_k}{\epsilon+\sum_{l}\omega_l},\\
\omega_k&=\exp\!\left[-\frac{(E-E_k)^2}{2s_k^2}\right],
\end{split}
\end{equation}
where $k=0$ is the continuum, $E_k$ is the energy of line $k$, $\epsilon=0.02$,
and $s_k=3\,\mathrm{FWHM}/2.355$ is the kernel width set by the chosen
resolution. The width is capped at half the
distance to the nearest other line, so that two close lines do not share
weight. The target does not depend on $\mathbf{z}$, so the encoder cannot use
the latent code to bypass the routing of events to the line components.

Training uses Adam \cite{Kingma2015Adam} with learning rate $2\times10^{-4}$,
gradient-norm clipping at $5$, batch size $4096$ and $40$ epochs. Early
stopping (patience $8$), best-checkpoint restoration and learning-rate halving
after $6$ epochs without improvement are applied to the validation loss
(Table~\ref{tab:arch}).

Three refinements complete the v1.0.0 training and modeling recipe, each
motivated by a failure mode observed in earlier versions:
\begin{itemize}
  \item \textbf{Prior refit.} After end-to-end training, the prior is refitted
        for $60$ epochs ($100$ epochs in extended $200$-epoch runs) with the
        encoder frozen, using six coupling layers and a $128$--$128$
        conditioner network, to reduce prior--posterior mismatch across the
        evaluated configurations.
  \item \textbf{Uncollided primaries.} In the primary-conditioned
        configurations, an additional mixture component is fixed at
        $\log_{10}E_{\mathrm{prim}}$ and enabled only when the crossing shares
        the species of its primary, representing primaries that reach the
        sphere without interacting.
  \item \textbf{Inward direction.} Generated crossings whose direction points
        outward from the sphere are resampled (Section~\ref{sec:gen}). A
        direction head in a local frame around the inward normal is also
        included in the codebase and is used in the NewAthena local-frame
        configuration (Section~\ref{sec:res-athena}).
\end{itemize}

\subsection{Generation and coupling with \geant{}}\label{sec:gen}
During generation, a particle species is sampled from the empirical type
fractions and a zone $\zeta$ from the per-species zone distribution; a latent
vector is drawn from $p_\psi(\mathbf{z}|\mathbf{c},\zeta)$ and decoded;
energy is sampled from Eq.~\ref{eq:mixture} and geometric variables from
their Gaussian heads; and the quantile transformers are inverted. Crossings
are placed onto the sphere using its recorded centre and radius in the frame of
the original mass model, then written to a \geant{}-readable text or chunked
binary file. Crossings pointing outward from the sphere are redrawn under the
same conditioning, which slightly reweights the angular distribution
(Section~\ref{sec:discussion}). The crossing efficiency $\chi$ is stored with
the model so that each generated crossing corresponds to $1/\chi$ primaries,
allowing conversion to event rates without double-counting secondaries. The
generated sample size is also chosen comparable to the real crossing sample
that defined the empirical tables.

In primary-conditioned mode, the full simulation supplies the list of primary
particles, MAGI generates the crossings associated with each primary, and the
primary energy is sampled from the empirical spectrum including its discrete
lines. A group identifier written with each crossing is carried through the
second-stage transport to every resulting deposit, enabling primary-level
attribution just as in a full simulation.

\section{Validation scenarios and methodology}\label{sec:validation}
\subsection{Mass models and sources}\label{sec:dataset}
We validated MAGI on three setups, summarised in Table~\ref{tab:data}. All
simulations use \geant{} 10.4.3 with the same binary and physics list on the
reference and MAGI arms of each comparison. The physics list is \texttt{SpacePhysics\_QBBC}, combining the \texttt{G4EmStandardPhysics\_SpacePhysics} electromagnetic constructor with the
\texttt{QBBC} hadronic model, radioactive decay, and atomic de-excitation
(fluorescence, Auger, and PIXE enabled). Single scattering
(\texttt{G4EmStandardSS}) is applied in a high-definition region around the detector.

\textbf{IAPS Triple} is a three-detector laboratory setup at INAF-IAPS (Rome)
modeled in GDML, with the scoring sphere centred at $(0,0,5)$\,mm and radius
$105$\,mm. It includes five sources: the $^{232}$Th, $^{226}$Ra, and $^{40}$K decay chains, and cosmic-ray muons and gammas. Training crossings come
from a cluster\footnote{Dual-socket Xeon 8268, 96 cores across 6 nodes, 384\,GiB RAM, 540 threads} campaign of $1.8\times10^{9}$ to $5.4\times10^{10}$ primaries,
with one model trained per source. The reference arm is a separate full
simulation of $4.95\times10^{9}$ to $1.26\times10^{11}$ primaries run with
independent seeds.

\textbf{SRON XFDM} is a laboratory measurement setup at SRON (Leiden) using a
multi-pixel TES array to study the background of an ALP search detector, with
simulations evaluating cosmic-ray-induced events with and without passive
shielding \cite{Vaccaro2023}. Besides cosmic rays, the setup was also simulated with $^{232}$Th,
$^{226}$Ra and $^{40}$K decay-chain sources; one model per chain was trained
and tested. The chains yield only 77 to 128 detector events in the full
simulation, too few for a precise closure, so they are used only for the
computational-cost estimate (Section~\ref{sec:res-cost},
Table~\ref{tab:cost}). All the sources crossing population forms a broad continuum
with a rich set of secondary species, with the sphere centred at
$(0,0,-507.66)$\,mm. Crossings are scored at a radius of $R=100$\,mm.

\textbf{NewAthena} is a proton-primary dataset simulated for the X-IFU instrument
on-board \emph{NewAthena} \cite{Lotti2021XIFUBackground,Lotti2026SPIE},
comprising 18 crossing species and \num{1120780} first-entry crossings on a
sphere of radius $73$\,mm. The reference arm is an independent full simulation
of the same configuration unseen during training.

\begin{table}[!htbp]
  \centering
  \caption{Validation setups. The reference arm is always a full \geant{}
  simulation; the MAGI arm is injected into the same mass model.}
  \label{tab:data}
  \footnotesize
    \begin{tabularx}{\columnwidth}{@{}>{\raggedright\arraybackslash}p{0.2\columnwidth}>{\centering\arraybackslash}X>{\centering\arraybackslash}X>{\centering\arraybackslash}X@{}}
    \toprule
    & IAPS Triple & SRON XFDM & NewAthena \\
    \midrule
    Sphere radius (mm)  & 105 & 100 & 73 \\
    Sources / types     & 5 sources & 4 sources & Protons, 18 types \\
    Reference arm ($N_{\text{primaries}}$)        & $4.95\times10^{9}$--$1.26\times10^{11}$ 
                        & $3.6\times10^{9}$ -- $3.6\times10^{10}$ 
                        & $1.40\times10^{11}$  \\
    MAGI arm ($N_{\text{crossings}}$)            & $3.6\times10^{6}$--$5.6\times10^{6}$
                        & $6.0\times10^{6}$
                        & $1.05\times10^{8}$ \\
    Models              & One per source & 3 seeds for CRs, one per radiosource & 3 seeds \\
    \bottomrule
  \end{tabularx}
\end{table}

\subsection{Metrics}\label{sec:metrics}
\paragraph{Detector-level ratio}
The primary validation injects MAGI-generated crossings into the same
\geant{} mass model used to build the training set, comparing the resulting
detector response against that of real crossings. Denoting by $N_{\mathrm{events}}$
the number of detector events produced by $N_{\mathrm{crossings}}$ injected
crossings, we define
\begin{equation}\label{eq:R}
  R \;=\;
  \frac{N^{\mathrm{MAGI}}_{\mathrm{events}} / N^{\mathrm{MAGI}}_{\mathrm{crossings}}}
       {N^{\mathrm{ref}}_{\mathrm{events}} / N^{\mathrm{ref}}_{\mathrm{crossings}}},
\end{equation}
with both arms evaluated through the same mass model, binary, physics list, and
scoring code. A value of $R=1$ indicates that a MAGI crossing produces detector
events at the same rate as a reference crossing, without requiring exposure,
detector area, or flux normalisation. When the reference is a full simulation,
the reference crossings are replaced by thrown primaries, and the MAGI
equivalent primary exposure is the number of injected crossings divided by
$\chi$.

\paragraph{Amplification and speed-up}
The statistical amplification
\begin{equation}\label{eq:amp}
  \mathcal{A}=\frac{R}{\chi}\, ,
\end{equation}
gives the number of thrown primaries in a full simulation equivalent at the
detector to one generated crossing, with an ideal surrogate reaching
$\mathcal{A}=1/\chi$. Because generated crossings must still be transported
through the interior, $\mathcal{A}$ alone does not measure compute savings.
The speed-up of a single accelerated simulation is
\begin{equation}\label{eq:speedup}
  S=\mathcal{A}\,\frac{c_{\mathrm{prim}}}{c_{\mathrm{cross}}},
\end{equation}
where $c_{\mathrm{prim}}$ is the cost of transporting one primary through the
full mass model and $c_{\mathrm{cross}}$ is the cost of transporting one
generated crossing through the interior, both measured in core-hours on the
same hardware. Because $S$ excludes the outer campaign that
collects the training sample, model training, and sample generation, it
represents an asymptotic limit for a given configuration. Letting $N_0$ be the
primaries behind the training set, $C_{\mathrm{outer}}=N_0 c_{\mathrm{prim}}$
the cost of recording them, $C_{\mathrm{train}}$ the training cost, and
$c_{\mathrm{gen}}$ the generation cost per re-injected crossing, a target
simulation of $T \times N_0$ primaries has net speed-up
\begin{equation}\label{eq:speedup_net}
S_{\mathrm{net}}(T)=\frac{T\,C_{\mathrm{outer}}}
{C_{\mathrm{outer}}+C_{\mathrm{train}}+C_{\mathrm{re-inj}}},
\end{equation}
where
\begin{equation}\label{eq:reinjection_cost}
    C_{\mathrm{re-inj}} = T\,C_{\mathrm{outer}}\,\chi\,\frac{(c_{\mathrm{gen}}+c_{\mathrm{cross}})}{c_{\mathrm{prim}}}\, ,
\end{equation}
is the re-injection cost. As $T$ grows large, $S_{\mathrm{net}}(T)$ approaches
$S$, whereas at $T=1$ it sits just below unity.

\paragraph{Statistical treatment}
Let $k$ denote the known exposure ratio of the MAGI arm to the reference arm.
Conditioned on the total event count
$N_{\mathrm{events}}^{\mathrm{MAGI}}+N_{\mathrm{events}}^{\mathrm{ref}}$ in a
given sample or energy band, the number of MAGI events follows a binomial
distribution with success probability $p=kR/(1+kR)$, where $R$ is given by
Eq.~\ref{eq:R}. Inverting the exact Clopper--Pearson interval for $p$
provides a $95\,\%$ confidence interval for $R$, while quoted $1\sigma$
uncertainties are obtained by propagating Poisson errors across both arms.

Spectral shapes are compared using two complementary tests: a $\chi^2$ test
restricted to bins with at least $10$ pooled events (with degrees of freedom
equal to the retained bin count), and an unbinned two-sample
Kolmogorov--Smirnov test on the logarithm of the deposited energy, which is
invariant under monotone log scaling and sensitive to shape differences
independently of the overall normalisation captured by $R$.

Because a non-significant difference test does not establish agreement, we
also evaluate statistical sensitivity and equivalence. The sensitivity, defined
as the relative shift in $R$ around unity detectable at $95\,\%$ confidence
with $80\,\%$ power, is approximated by
$(1.96+0.84)\sqrt{1/n_{\mathrm{M}}+1/n_{\mathrm{R}}} \approx
2.8\sqrt{1/n_{\mathrm{M}}+1/n_{\mathrm{R}}}$ (where $n_{\mathrm{M}}$ and
$n_{\mathrm{R}}$ are the event counts in the MAGI and reference samples), with
$10\,\%$ and $5\,\%$ set as target thresholds where statistics allow.
Equivalence to unity within a margin $\delta$ is assessed using two one--sided
tests at the $5\,\%$ level (TOST): $R$ is considered equivalent to $1$ within
$\pm\delta$ when its $90\,\%$ confidence interval falls inside
$[1-\delta,1+\delta]$, tested for $\delta=10\,\%$ and $\delta=5\,\%$. The
power of TOST at $R=1$ for a relative uncertainty $s$, given by
$2\Phi(\delta/s-1.645)-1$, is reported alongside each result because a sample
with $s\gtrsim 6\,\%$ cannot pass the $\pm 10\,\%$ criterion even if the true
ratio equals unity. Finally, to verify the calibration of the $\chi^2$
statistic, the jobs for each source are split $20$ times into two
random halves and compared directly (\geant{} against \geant{}).

\paragraph{Marginal deviation and classifier test} One--dimensional marginals are evaluated using the Poisson-weighted RMS of
generated-to-real residuals across $50$ equal-count real bins, normalised so
that two real samples yield $1.00\pm0.03$, excluding line windows. A
calibrated gradient-boosting classifier trained to distinguish Geant4 produced from
MAGI generated crossings provides an area under the ROC curve (AUC) quantifying
multivariate discrepancy, with $0.5$ corresponding to indistinguishable
distributions, which is the target. We report the mean and standard deviation across ten
replications using independent generation seeds, reference subsets of
\num{400000} crossings, and classifier splits, treating two AUC values as
distinct only when they differ by more than roughly $1\%$.

\subsection{Configurations and diagnostic variants}\label{sec:configs}
Although this study documents the v1.0.0 release of MAGI, specific
choices are tailored to each benchmark and diagnostic test:
\begin{itemize}
  \item \textbf{Standard v1.0.0 recipe.} Models are trained end to end for
        $40$ epochs with geometric quantile transformers fitted on a
        $10^{4}$-row subsample, followed by a $60$-epoch prior refit with
        the encoder frozen.
  \item \textbf{Benchmark configurations (v1.0.0).} IAPS Triple and SRON
        XFDM use the global direction frame, whereas \emph{NewAthena} uses the
        local inward-normal frame across three initialisation seeds to probe a
        more complex multi-species ($18$ species) proton regime, two detector
        channels (TES and CryoAC), and seed-to-seed variance.
  \item \textbf{Maintenance patch v1.0.1.} Fits geometric quantile
        transformers on the full training sample and adds discrete-line
        sampling for primary energies, preserving the validated v1.0.0
        detector closures (Section~\ref{sec:discussion} and Software
        availability).
  \item \textbf{Diagnostic variants.} Extended training ($200$ epochs, with a
        $100$-epoch prior refit), exponential weight averaging, global-frame
        thinning, optional latent-bank sampling (\texttt{--latent-bank}), and
        rejected architectural tweaks are evaluated as targeted diagnostics in
        Sections~\ref{sec:res-athena} and~\ref{sec:discussion} against the
        same metrics.
\end{itemize}

\section{Results}\label{sec:results}
\begin{figure}[!htbp]
  \centering
  \includegraphics[width=\linewidth]{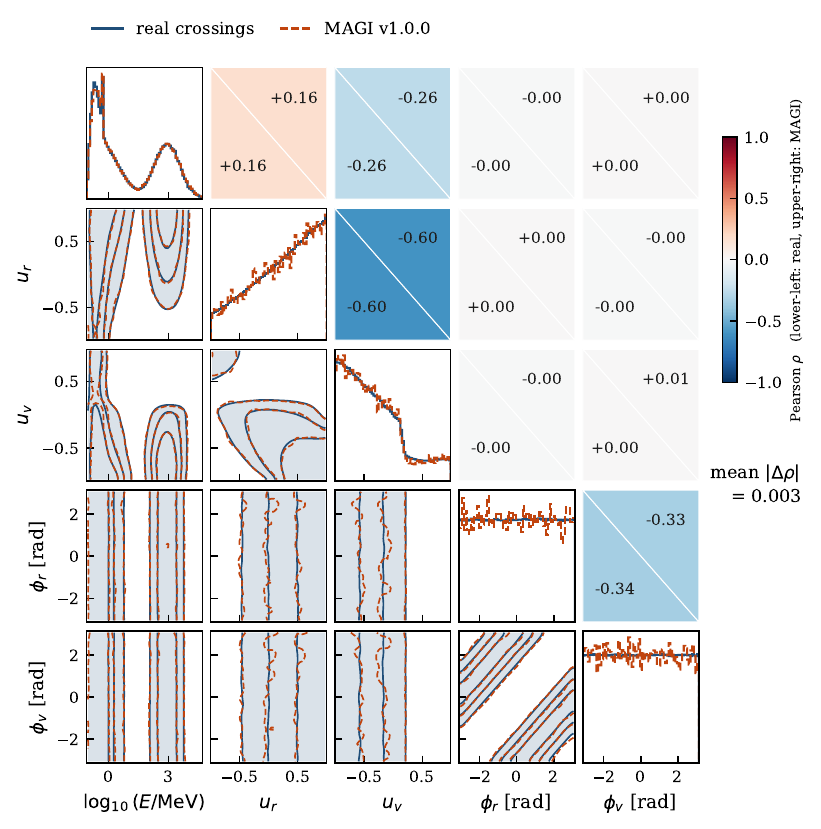}
  \caption{Representative surface-crossing comparison on the cosmic-ray
  dataset, \num{3737351} real crossings against $4\times10^{5}$ generated
  by the released model. Lower triangle: 2D density contours enclosing $39$,
  $68$, and $86.5\,\%$ of the mass; diagonal: normalised marginals; upper
  triangle: real (lower-left) and generated (upper-right) Pearson
  correlation on a common colour scale.}
  \label{fig:corner}
\end{figure}

We present the validation of MAGI~v1.0.0 across the three benchmark setups
introduced in Section~\ref{sec:validation}, progressing from phase-space
behaviour on the scoring surface to end-to-end detector closures and
computational performance. Before examining each configuration in detail,
Fig.~\ref{fig:corner} illustrates a representative comparison between real and
generated surface crossings on the cosmic-ray dataset of SRON XFDM, showing close
agreement across the continuous phase-space variables and correlation
structure (mean correlation-matrix residual of $0.003$, maximum of $0.006$,
and two-dimensional density contours matching within line thickness).
Analogous crossing-level comparisons were inspected across the sources and
configurations studied in this work; in
the subsections that follow, we summarise those distributions through their
per-bin residual RMS values and focus each subsection on detector-level
spectral closures, agreement regimes, and specific discrepancies.

\subsection{SRON XFDM}\label{sec:SRON-XFDM}
On the SRON XFDM cosmic-ray setup, the crossing-level residuals confirm that
the v1.0.0 recipe improves energy modeling while leaving residual bin-scale
structure in geometry. For energy, the per-bin RMS is $3.43\pm0.10$ after
the prior refits, and $2.3$--$3.1$ across three models retrained with the
full v1.0.0 recipe, whereas the four geometric marginals stay between $4.1$
and $4.9$ for every model, showing single-bin features of $\pm 5$ to
$\pm 10$ standard deviations at recurring positions in $u_r$.
Line positions are reproduced to better than $0.5$\,eV by construction
of Eq.~\ref{eq:mixture}. In the $510.5$--$511.5$\,keV window, the photon
fraction is $5.01\pm0.05\,\%$ with the initial warp against $3.47\pm0.01\,\%$
in the real sample, and $3.44\pm0.04\,\%$ when the warp is fitted with line
energies excluded, showing that excluding discrete lines removes the artificial
annihilation-line excess. Away from the line, the spectrum agrees within
roughly $10\,\%$ per bin from $10^{2}$ to $3\times10^{4}$\,keV.

At the detector level, the
model\footnote{\texttt{v1\_0\_CR\_A2\_seed42\_priorrefit\_wide}} was injected
into the same GDML mass model using $6.0\times10^{6}$ crossings without
inward redraw ($97.46\,\%$ already point inward). The reference arm is an
independent full \geant{} simulation of the cosmic-ray source in the same mass
model, comprising $90$ jobs of $1.2\times10^{8}$ primaries ($1.08\times10^{10}$
primaries in total) and yielding $7.7\times10^{7}$ inward crossings. The
reference exposure is given by its thrown primaries, while the MAGI exposure
is the number of injected crossings divided by the training-set crossing
efficiency $\chi=6.921\times10^{-3}$, corresponding to $8.7\times10^{8}$
equivalent primaries.

\begin{figure}[t]
\centering
\includegraphics[width=0.9\columnwidth]{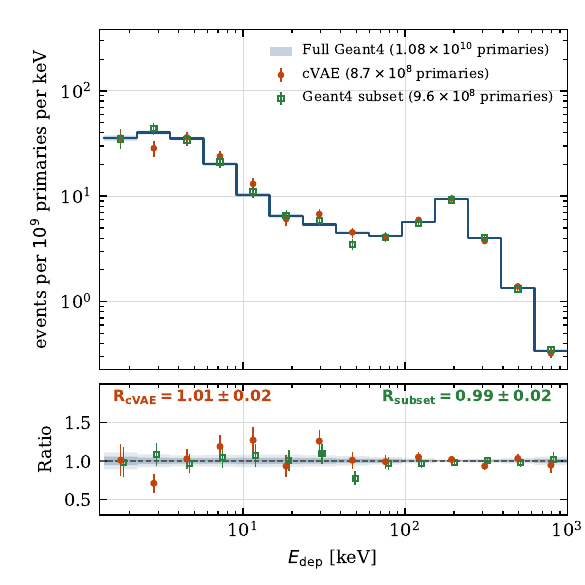}
\caption{SRON XFDM cosmic rays, summed deposit per event in the detectors. Full \geant{} reference
($1.08\times10^{10}$ primaries, band $\pm1\sigma$), MAGI v1.0 ($6.0\times10^{6}$ injected crossings,
$8.7\times10^{8}$ primaries) and a subset of full \geant{} with a comparable number of primaries ($9.6\times10^{8}$), per $10^{9}$ primaries and keV. The lower panel shows the Poisson pulls per
bin, with the $\pm1\sigma$ and $\pm2\sigma$ bands. $R=1.01\pm0.02$ above $0.1$\,keV.}
\label{fig:sron-closure}
\end{figure}

Fig.~\ref{fig:sron-closure} shows the resulting deposited spectra and
demonstrates that MAGI reproduces both the overall event rate and the spectral
shape across the detector response. Above $0.1$\,keV, the event-rate ratio is
$R=1.01\pm0.02$ ($2531$ MAGI events against $31246$ reference events,
$95\,\%$ interval $0.97$--$1.05$), and its $90\,\%$ interval ($0.975$--$1.044$)
lies within $\pm 5\,\%$. Within the $0.2$--$30$\,keV relevant band we obtain
$R=1.05$ ($352$ against $4176$ events, $95\,\%$ interval $0.94$--$1.17$), and
in the $1$--$20$\,keV band relevant to this detector we obtain $R=1.00$
($281$ against $3508$ events, $95\,\%$ interval $0.88$--$1.13$), so all bands
remain consistent with unity.

Between $0.1$\,keV and $1$\,MeV, the spectral comparison yields $\chi^2=30.7$
for $24$ bins ($p=0.16$) and a Kolmogorov--Smirnov statistic of $D=0.020$
($p=0.33$), indicating no significant shape discrepancy over the broad
spectrum. Between $0.2$ and $30$\,keV, we find $\chi^2=19.2$ for $10$ bins
($p=0.04$) and $D=0.070$ ($p=0.08$). A $\chi^2$ of $16.7$ ($p=0.08$) between
odd and even reference jobs shows that the reference sample fluctuates at a
similar scale, and the largest residual pulls ($-1.9\sigma$ at
$2.5$--$3.5$\,keV, $-2.5\sigma$ at $14.7$--$21$\,keV, and $+2.0\sigma$ at
$21$--$30$\,keV) alternate in sign with no systematic trend. The detection
sensitivity at $80\,\%$ power is $5.8\,\%$ over all deposits above $0.1$\,keV,
and $15.5\,\%$ in the relevant band, indicating that the narrow band is
limited by the $352$ MAGI events rather than the reference; reaching $5\,\%$
sensitivity in the narrow band would require roughly $2.6\times10^{7}$
crossings ($4.4$ times the current injection). In the new reference run, the
crossing efficiency is $7.10\times10^{-3}$ against $6.921\times10^{-3}$ in
the training set; evaluating $R$ above $0.1$\,keV with the reference $\chi$
gives $1.035$, still within the same $95\,\%$ interval.

The $^{232}$Th, $^{226}$Ra and $^{40}$K chains of the SRON XFDM setup could not be 
closed to the precision reached for cosmic rays. The full simulations of 
$3.6\times10^{9}$ decays for $^{232}$Th and $^{226}$Ra and $3.6\times10^{10}$ for 
$^{40}$K cost $365$, $282$ and $431$\,core-h, yet they yield only $128$, $99$ and $77$ detector events, because the crossing 
efficiency is $2\times10^{-3}$ to $1.5\times10^{-4}$. Re-injecting 
$6.0\times10^{6}$ crossings per arm gives $R=1.19\pm0.19$ for $^{232}$Th ($70$ reference against $83$ MAGI events) and 
$R=1.31\pm0.19$ for $^{226}$Ra ($82$ against $109$), consistent with unity within $1.0\sigma$ and $1.6\sigma$. For 
$^{40}$K, $3.6\times10^{6}$ injected crossings produce $6$ detector events, so 
no closure is quoted. Halving the $^{232}$Th and $^{226}$Ra bands needs four 
times the decays, about $1.5\times10^{3}$ and $1.1\times10^{3}$\,core-h for each full 
simulation. The surrogate removes this scaling for the MAGI arm: a generated 
crossing costs a fraction of a Geant4 decay, so more statistics come from generating crossings and not from repeating 
the full run. These sources therefore test the model only weakly. They fix the 
amplification and the cost of Table~\ref{tab:cost}, which depend on 
$\chi$ and the cost per crossing and not on $R$. Source-specific defects are discussed in Section~\ref{sec:discussion}.

\subsection{IAPS Triple}\label{sec:res-iaps}

To validate MAGI on IAPS Triple, each source was compared against a new full
simulation on the cluster using independent random seeds after the training
crossings were recorded:
$1.80\times10^{10}$ ($^{232}$Th), $2.16\times10^{10}$ ($^{226}$Ra),
$1.26\times10^{11}$ ($^{40}$K), $2.7\times10^{10}$ ($\gamma$), and
$4.95\times10^{9}$ ($\mu$) thrown primaries. Their thrown primary counts set
the reference exposures. In parallel, generated crossings from the released
models were injected into the same GDML geometry: five times the
training-crossing statistics across six independent jobs for $^{232}$Th,
$^{226}$Ra, $^{40}$K, and $\gamma$, and seven times across eight independent
jobs ($5.58\times10^{6}$ inward crossings) for $\mu$. For each MAGI arm, the
equivalent primary exposure is the injected crossing count divided by the
training-set crossing efficiency $\chi$, scaled by one minus the outward
crossing fraction ($5.3\,\%$, $5.2\,\%$, $1.1\,\%$, and $1.0\,\%$ for $^{232}$Th,
$^{226}$Ra, $^{40}$K, and $\gamma$; no outward correction is applied to $\mu$).
In all cases, we compare the summed energy deposit per event across the
detectors between $6$\,keV and $3$\,MeV.

\begin{figure*}[!ht]
\centering
\includegraphics[width=0.8\linewidth]{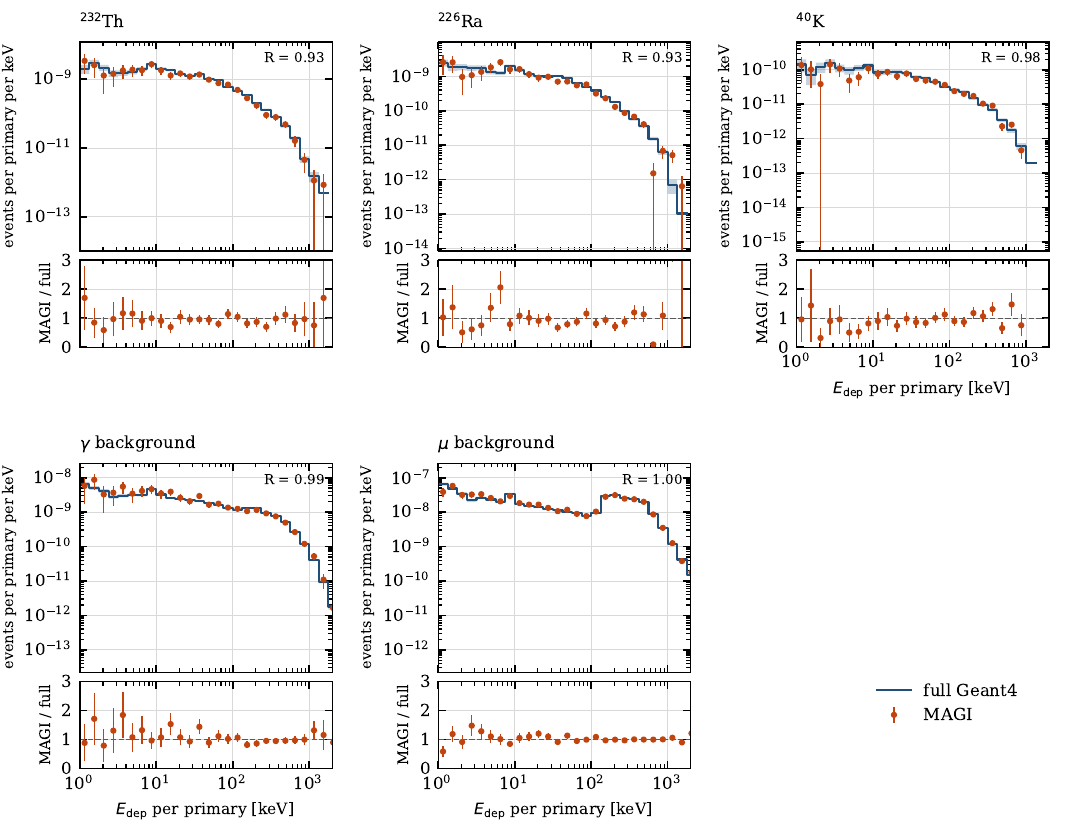}
\caption{Detector response on IAPS Triple, full \geant{} (line) and MAGI
(points) for the five sources, with the ratio MAGI over full in the lower
panels. Error bars and bands at $1\sigma$.}
\label{fig:iapsspectra}
\end{figure*}

Table~\ref{tab:iaps} and Fig.~\ref{fig:iapsspectra} summarise the resulting
detector closure. Pooled across all five sources, \num{14836} MAGI events and
\num{100127} reference events give $R=1.00\pm0.01$ ($95\,\%$ interval
$0.98$--$1.02$, sensitivity $3\,\%$), largely driven by $\mu$, which accounts
for $94\,\%$ of the combined rate and shows close agreement across the
spectrum. Every individual source has a $95\,\%$ interval containing unity,
and spectral comparisons ($\chi^2$ and Kolmogorov--Smirnov) do not reject
consistency for $^{232}$Th, $^{40}$K, $\gamma$, $\mu$, or the pooled
spectrum. The $\mu$ sample, which has the highest statistics, achieves
$\chi^2=18.4$ over $22$ bins and a rate agreement of $0.1\,\%$. For
$^{226}$Ra, $\chi^2$ is higher ($37.7$ for $19$ bins, $p=0.006$) while the
Kolmogorov--Smirnov test remains non-significant, reflecting isolated bin
fluctuations ($6$--$8$\,keV at $+3.1\sigma$, $33$--$43$\,keV at
$-2.7\sigma$, $551$--$731$\,keV at $-2.5\sigma$, and $969$--$1285$\,keV at
$+2.4\sigma$) rather than a systematic shape shift. Across ten spectral tests
in total, this $^{226}$Ra result is not corrected for multiplicity and is
treated as descriptive.

\begin{table*}[!t]
\centering
\caption{Detector-level closure on IAPS Triple, between $6$\,keV and $3$\,MeV, against the reference. The $1\sigma$ Poisson uncertainty includes the counts of both arms, and the exact $95\,\%$ interval is conditional binomial; the $\chi^2$ and the Kolmogorov--Smirnov test compare the spectra, and the sensitivity is defined in Section~\ref{sec:metrics}. The last column is the pooled value, which sums the per-primary rates of the five sources with equal weight and adds the errors in quadrature; the Kolmogorov--Smirnov test is not defined for it.}
\label{tab:iaps}
\small
\begin{tabular}{@{}lcccccc@{}}
\toprule
& $^{232}$Th & $^{226}$Ra & $^{40}$K & $\gamma$ & $\mu$ & Pooled \\
\midrule
Events, MAGI / full & 436 / 3196 & 443 / 2960 & 458 / 1349 & 705 / 18609 & 12794 / 74013 & 14836 / 100127 \\
$R$ & $0.93\pm0.05$ & $0.93\pm0.05$ & $0.98\pm0.05$ & $0.99\pm0.04$ & $1.00\pm0.01$ & $1.00\pm0.01$ \\
$95\,\%$ interval & $0.84$--$1.03$ & $0.84$--$1.02$ & $0.88$--$1.09$ & $0.92$--$1.07$ & $0.98$--$1.02$ & $0.98$--$1.02$ \\
$\chi^2$/bins ($p$) & $8.0/18$ ($0.98$) & $37.7/19$ ($<0.01$) & $13.3/18$ ($0.77$) & $17.0/22$ ($0.77$) & $18.4/22$ ($0.68$) & $18.1/22$ ($0.70$) \\
KS $D$ ($p$) & $0.023$ ($0.99$) & $0.042$ ($0.50$) & $0.044$ ($0.50$) & $0.042$ ($0.17$) & $0.006$ ($0.82$) & -- \\
Sensitivity ($\%$) & $14$ & $14$ & $15$ & $11$ & $3$ & $3$ \\
\bottomrule
\end{tabular}
\end{table*}

Table~\ref{tab:iaps} shows that single radioactive and photon sources have
sensitivities between $11\,\%$ and $15\,\%$, so only $\mu$ and the pooled
estimate have enough statistical power to test equivalence at the $5\,\%$
level. Their $90\,\%$ confidence intervals ($0.98$--$1.02$ for $\mu$ and
$0.98$--$1.01$ for the pooled value) lie inside $[0.95,1.05]$ (power $1.00$
at $R=1$), confirming equivalence within tight bounds. For $\gamma$, the
$90\,\%$ interval ($0.93$--$1.05$) passes only at $\pm 10\,\%$ (power $0.66$
at $R=1$). For $^{232}$Th, $^{226}$Ra, and $^{40}$K, the confidence
intervals are too wide to demonstrate equivalence, and even at $5\,\%$
relative uncertainty they would have low power ($0.25$, $0.25$, and $0.16$)
at $\pm 10\,\%$, meaning non-rejection reflects limited counts rather than
proof of exact equivalence. To verify that the $\chi^2$ statistic behaves as
expected under pure Monte Carlo fluctuations, we split the cluster jobs
randomly into two halves $20$ times for each source: the mean $\chi^2$ per bin
between halves ranges from $0.95$ to $1.07$, and the job-to-job count
variance is consistent with Poisson statistics ($0.84$ to $1.23$ times the
mean).

Separating events by the number of detector dies with a deposit above
$6$\,keV gives ratios of $0.995$ ($0.971$--$1.019$) for one die, $1.003$
($0.965$--$1.042$) for two dies, and $1.012$ ($0.964$--$1.062$) for three
dies, showing that multi-die coincidence rates and spatial sharing across
the three detectors are preserved despite independent crossing generation.

Meanwhile, $^{232}$Th and $^{226}$Ra both sit at $R=0.93$ ($1.5$ and $1.6$
standard deviations below unity, within their $95\,\%$ intervals). This
$7\,\%$ deficit also appears against the earlier cluster run ($0.92$ and
$0.89$), indicating a mild, persistent model limitation on the two decay
chains rather than a statistical fluctuation of one reference sample; at the
crossing level, these two models show slightly higher per-bin RMS values
($5.5$ and $5.3$) than the other three sources ($4.2$ to $4.9$).


\subsection{NewAthena/X-IFU}\label{sec:res-athena}
\begin{figure}[!t]
  \centering
  \includegraphics[width=0.78\columnwidth]{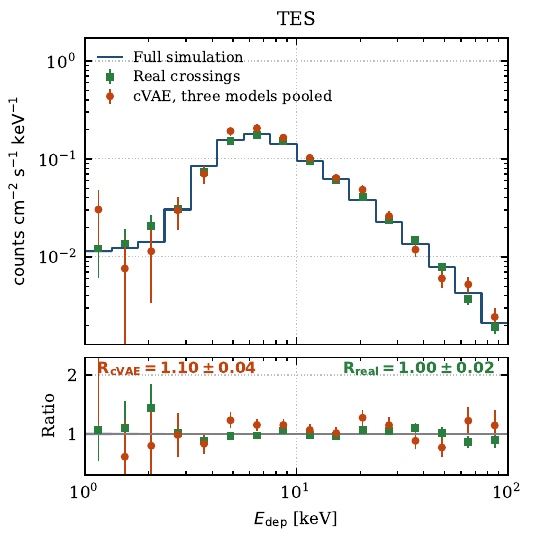}\\[0.3em]
  \includegraphics[width=0.78\columnwidth]{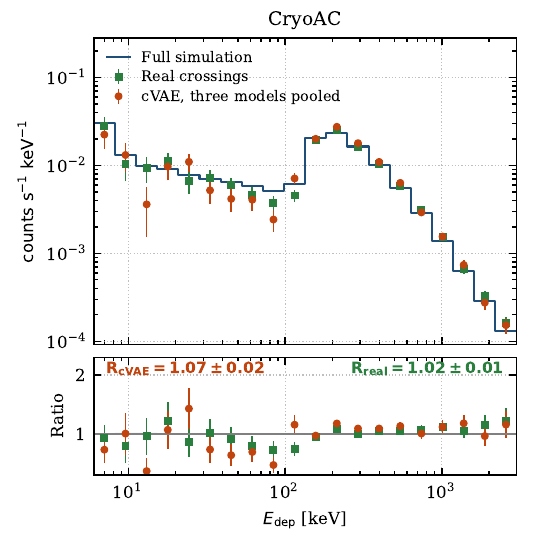}
  \caption{Detector response on the \emph{NewAthena} proton set, TES (top) and
  CryoAC (bottom): independent full simulation, real crossings re-injected, and cVAE
  crossings injected (local direction frame, learned prior, the three initialisations pooled, $R=1.10\pm0.04$ on the TES and $1.07\pm0.02$ on the CryoAC), with the ratio to the full simulation in the lower panels.
  Error bars at $1\sigma$.}
  \label{fig:athena}
\end{figure}

Unlike IAPS Triple, where one model is trained per source, the
\emph{NewAthena} proton study evaluates three models trained on the same
dataset split with different initialisation seeds for a single proton primary
source. Each model is trained on first-entry crossings after removing outward
crossings, using the learned conditional prior, and parameterising direction
in the local frame of each crossing point via the inward polar cosine $\mu$
and azimuth $\psi$ around the inward normal, measured from the direction of
increasing polar angle (\texttt{magi/core/geometry.py}). Crossings generated
by each seed are injected into the full mass model over an equivalent
exposure of $3.5\times10^{7}$ primaries per model, $1.05\times10^{8}$
pooled, and compared against an independent full simulation of
$1.40\times10^{11}$ primaries, both individually and pooled across the three
seeds (Fig.~\ref{fig:athena} and Table~\ref{tab:athena}).

In the pooled baseline sample, the MAGI-to-reference event-rate ratio is
$R=1.10\pm0.04$ on the Transition Edge Sensor (TES) and $1.07\pm0.02$ on
the Anti-Coincidence Detector (CryoAC), with exact $95\,\%$ confidence
intervals of $1.04$--$1.19$ and $1.02$--$1.12$, and reduced chi-square
values $\chi^2/\mathrm{ndf}$ of $1.32$ and $1.77$. This indicates a moderate
positive bias that remains bounded at the pooled level on CryoAC, whereas on
TES the $95\,\%$ interval extends slightly beyond $\pm 10\,\%$. Individual
seeds give $R=1.075$, $1.096$, and $1.168$ on the TES, and $1.025$,
$1.033$, and $1.152$ on the CryoAC (spreads of $0.09$ and $0.13$), showing
that one seed drives most of the upward shift while the other two remain
closer to unity. The excess is concentrated around the spectral peak,
between $3$ and $100$\,keV on the TES and between $100$ and $300$\,keV on
the CryoAC.

To separate modeling effects from the simulation and injection workflow, real
crossings from the same proton showers were re-injected in the same way,
yielding $R=1.00\pm0.02$ on the TES and $1.02\pm0.01$ on the CryoAC
(Table~\ref{tab:athena}). The injection chain and differences between the two
full simulations therefore account for less than $3\,\%$ of the rate,
confirming that the positive bias in MAGI comes from the surrogate model
rather than the re-injection pipeline; the corresponding $\chi^2$ is $12.9$
($p=0.97$) on the TES and $71.3$ on the CryoAC ($p=1.4\times10^{-6}$), showing that the CryoAC
spectral shape already differs between the two full runs prior to surrogate
modeling.

Table~\ref{tab:athena} also summarises the two training adjustments tested
across the same three initialisations to reduce seed-to-seed variance.
Exponential weight averaging across epochs (decay factor $0.8$) leaves the
mean essentially unchanged while widening the TES spread to $0.27$, showing
that temporal smoothing of weights does not stabilise initialisation
sensitivity. Training for $200$ epochs instead of $40$ keeps two seeds near
$1.05$ on the TES and $0.98$--$1.02$ on the CryoAC, whereas the third reaches
$1.55$ on the TES and $1.47$ on the CryoAC ($\chi^2/\mathrm{ndf}$ of $5.5$
and $7.8$), indicating that longer training can amplify an outlier seed.
Even in this outlier model, the fraction of crossings with $\mu<0.1$ is
$1.17$ times the real value, matching the other two seeds and failing to
single it out. Across the baseline recipe, single-model closures lie roughly
between $1.0$ and $1.25$ (up to $1.55$ in the extended run), and the origin
of the variance across initialisations remains open; this discrepancy and its
diagnostics are examined further in Section~\ref{sec:discussion}.

\begin{table}[!htbp]
\centering
\caption{Detector-level closure summary on the \emph{NewAthena} proton set
for TES and CryoAC across the baseline pooled cVAE, re-injected real
crossings, individual baseline seeds, and training adjustments.}
\label{tab:athena}
\footnotesize
\begin{tabularx}{\columnwidth}{@{}>{\raggedright\arraybackslash}p{0.22\columnwidth}>{\raggedright\arraybackslash}X>{\raggedright\arraybackslash}X@{}}
\toprule
Setup & TES & CryoAC \\
\midrule
Pooled cVAE ($1.05\times10^{8}$ eq.\ prim.)
  & $R=1.10\pm0.04$ (95\,\% CI $1.04$--$1.19$, $\chi^2/\mathrm{ndf}=1.32$)
  & $R=1.07\pm0.02$ (95\,\% CI $1.02$--$1.12$, $\chi^2/\mathrm{ndf}=1.77$) \\
Re-injected real crossings
  & $R=1.00\pm0.02$ ($\chi^2=12.9$, $p=0.97$)
  & $R=1.02\pm0.01$ ($\chi^2=71.3$, $p=1.4\times10^{-6}$) \\
Baseline seeds
  & $1.075,\;1.096,\;1.168$ (spread $0.09$)
  & $1.025,\;1.033,\;1.152$ (spread $0.13$) \\
Weight avg.\ (decay $0.8$)
  & $0.991,\;1.132,\;1.256$ (spread $0.27$)
  & -- \\
Extended ($200$ epochs)
  & $1.047,\;1.047$, outlier $1.553$ ($\chi^2/\mathrm{ndf}=5.5$)
  & $0.98,\;1.02$, outlier $1.47$ ($\chi^2/\mathrm{ndf}=7.8$) \\
\bottomrule
\end{tabularx}
\end{table}

\subsection{Computational cost}\label{sec:res-cost}
Evaluating the practical gain of MAGI requires comparing the statistical
amplification $\mathcal{A}$ against the transport cost of generated
crossings and the fixed overhead of building and training the model.
Table~\ref{tab:cost} reports these quantities across the tested configurations
for v1.0.0 models, combining timing measurements from a six-job-per-arm
laptop setup\footnote{Apple MacBook Air, M1 chip (4 performance and 4 efficiency cores), 16 GB RAM, macOS, Geant4 10.4.3.} (as initially reported in \cite{Monastra2026ML4ASTRO3}), full
cluster campaigns, and training runs on a Jupyter Hub CPU (Intel Xeon Gold 6252N)\footnote{Where hardware differs between arms, $c_{\mathrm{prim}}$ is taken from the
cluster run for IAPS Triple and for SRON XFDM $^{232}$Th and $^{226}$Ra and
from the laptop otherwise, whereas $c_{\mathrm{cross}}$ is measured on the
laptop; timing the injection arm directly on the full-simulation cluster node
is underway.}.

Generation and training overheads are modest once amortized over large
samples. Generating $10^{6}$ crossings takes $46$\,s on one thread, giving
$c_{\mathrm{gen}} = 1.27\times10^{-8}$\,core-h per crossing. Earlier models
required $10$ to $24$\,core-h to train using $12$ threads on the Hub CPU.
For the largest model, IAPS Triple $\mu$ including the prior refit, full
training takes $23\,697$\,s on $1$ thread ($6.6$\,core-h), $10\,223$\,s on
$4$ threads ($11.4$\,core-h), and $8105$\,s on $12$ threads ($27.0$\,core-h,
of which $3284$\,s corresponds to the refit). Because wall-clock speed-up
is $2.32\times$ at $4$ threads and $2.92\times$ at $12$ threads, core-hours
increase with thread count; we therefore adopt the conservative ceiling
$C_{\mathrm{train}}=27.0$\,core-h across all columns (single-core runs cost
roughly four times less).

Across setups, $\mathcal{A}$ varies from $145$ for SRON XFDM cosmic rays to
\num{12175} for IAPS Triple $^{40}$K, reflecting how strongly the outer
geometry attenuates rarer sources. However, on average each generated crossing is $3$
to $180$ times more expensive to transport than a thrown primary because it
starts inside the mass model, where the energy and step cuts are finer; for cosmic rays, where a crossing costs the equivalent of $68$
primaries against an amplification of $145$, the net margin is small. The
asymptotic speed-up $S$ of Eq.~\ref{eq:speedup} therefore spans from
$2.0$ (\emph{NewAthena} protons) to $247$ (SRON XFDM $^{40}$K). When the
initial outer campaign, training, and re-injection are accounted for via
Eq.~\ref{eq:speedup_net} over a target of $T \times N_0$ primaries,
$S_{\mathrm{net}}(T)$ stays near $1$ at $T=1$ (where the outer campaign is
paid in full by both arms), rises to $190$ for SRON XFDM $^{40}$K and $108$
for IAPS Triple $^{40}$K at $T=10^{3}$, and approaches $S$ for large values of $T$.

In the multi-variant workflow, the outer simulation is paid only once across
interior design iterations, so each subsequent variant incurs only generation
and inner transport costs. The cumulative time saving then grows with the number
of variations of the geometry to be tested toward the ratio of full-geometry to inner-geometry
transport cost.

\begin{table*}[!t]
  \centering
  \caption{Amplification and speed-up across setups. $N_0$ is the number of
  primaries behind the training set, $\chi$ is the crossing efficiency, costs
  $c$ are expressed in core-hours, and $T$ is in units of $N_0$. $c_{\mathrm{prim}}$ comes from the
  cluster for IAPS Triple and for SRON $^{232}$Th and $^{226}$Ra, and from the
  laptop otherwise; $c_{\mathrm{cross}}$ comes from the laptop.}
  \label{tab:cost}
  \footnotesize
    \begin{tabular}{@{}lcccc@{\hspace{1.4em}}ccccc@{\hspace{1.4em}}c@{}}
    \toprule
    & \multicolumn{4}{c}{SRON XFDM} & \multicolumn{5}{c}{IAPS Triple} & NewAthena \\
    \cmidrule(lr){2-5}\cmidrule(lr){6-10}\cmidrule(lr){11-11}
    & $^{232}$Th & $^{226}$Ra & $^{40}$K & CR & $^{232}$Th & $^{226}$Ra & $^{40}$K & $\gamma$ & $\mu$ & p \\
    \midrule
    $N_0$ ($10^{9}$)                 & 3.6 & 3.6 & 36 & 0.54 & 5.4 & 5.4 & 54 & 2.7 & 1.8 & 0.35 \\
    $1/\chi$                         & 464 & 601 & 6542 & 144.5 & 668 & 869 & 12175 & 276 & 153 & 357 \\
    $c_{\mathrm{prim}}$ ($10^{-8}$)  & 10.1 & 7.83 & 1.28 & 28.6 & 16.8 & 14.3 & 2.54 & 12.0 & 62.6 & 29.0 \\
    $c_{\mathrm{cross}}$ ($10^{-7}$) & 3.31 & 3.63 & 3.39 & 194 & 22.6 & 20.3 & 25.3 & 30.6 & 232 & 527 \\
    $S$, Eq.~\ref{eq:speedup}      & 142 & 130 & 247 & 2.1 & 50 & 61 & 122 & 10.8 & 4.1 & 2.0 \\
    $S_{\mathrm{net}}$, $T=10$         & 8.7 & 8.5 & 9.1 & 1.7 & 8.1 & 8.3 & 9.1 & 5.0 & 2.9 & 1.6 \\
    $S_{\mathrm{net}}$, $T=10^{3}$     & 119 & 110 & 190 & 2.1 & 47 & 57 & 108 & 10.6 & 4.1 & 2.0 \\
    \bottomrule
  \end{tabular}
\end{table*}

\section{Discussion and limitations}\label{sec:discussion}
Overall, the released v1.0.0 models achieve strong performance and make
MAGI already practical and broadly usable for accelerating multi-stage
background simulations. At the detector level, the released v1.0.0 models
reproduce the response of the laboratory setups well. On IAPS Triple, the
pooled event-rate ratio over the five sources is $R=1.00\pm0.01$; on SRON
XFDM, the cosmic-ray closure gives $R=1.01\pm0.02$ above $0.1$\,keV and
$R=1.05$ ($95\,\%$ interval $0.94$--$1.17$) in the $0.2$--$30$\,keV band.
At the crossing level, the correlation structure of the cosmic-ray
population is reproduced to a mean residual of $0.003$, with the $511$\,keV
annihilation line matching its measured intensity. 

Agreement is not uniform
across all regimes: the $^{232}$Th and $^{226}$Ra decay-chain
models on IAPS Triple lie $7\,\%$ below unity (within their $95\,\%$
confidence intervals), and on \emph{NewAthena} the pooled closure over
three initialisations sits $10\,\%$ high on the TES ($R=1.10\pm0.04$) and
$7\,\%$ high on the CryoAC ($R=1.07\pm0.02$), with single-seed models
spanning $0.99$ to $1.55$ of the reference. The measured limitations
separate into three architectural issues inherent to the
independent-crossing cVAE formulation, together with a set of preprocessing
and source-specific defects.

\paragraph{Prior and posterior mismatch}
On SRON XFDM cosmic rays, the gradient-boosting classifier yields an AUC of
$0.649$ for a retrained v1.0.0 model and $0.624$ after the prior refit
(standard deviation $0.004$ across three seeds), compared with $0.500$ for
real against real. Diagnostic decoding on the same setup gives an AUC of
$0.528$ when latents are drawn from the encoder posterior, against $0.594$
when latents are drawn from the refitted prior. The decoder heads therefore
represent the crossing distribution accurately once supplied with a
consistent latent vector, and roughly $80\,\%$ of the excess AUC above $0.500$
prior to refitting arises from mismatch between the prior and the aggregate
posterior. Even though the refitted prior is nearly indistinguishable from the
aggregate posterior in latent space (classifier AUC $0.515$), the decoded gap
shrinks by only about one third, because the decoder has learned sharp
structure only in regions populated by the encoder. The \emph{NewAthena} model exhibits the same pattern: the normalised
per-bin RMS residuals of $u_r$, $u_v$, $\phi_r$, and $\phi_v$ are $0.70$,
$0.93$, $0.74$, and $0.77$ with posterior latents (near the statistical floor
of $1.00$), rising to $2.78$, $3.00$, $2.42$, and $3.55$ with prior latents.
A latent-free autoregressive factorisation of the crossing density would
eliminate the prior altogether and represents a natural direction for future
development.

\paragraph{Latent bank and the risk of memorisation}
As an alternative to sampling from the learned prior, drawing $\mathbf{z}$
directly from the encoded training events (a latent bank) bypasses the prior
mismatch: on a single-seed \emph{NewAthena} model, it lowers the classifier
AUC from $0.558$ to $0.517$ and reduces the fraction of crossings with
$\mu<0.1$ from $1.23$ to $1.02$ times the real value. However, this gain comes
at the cost of reusing from the training set, biasing the distributions and risking oversampling. \\
Using this approach, for photon crossings produced by proton primaries, the median distance to the nearest training crossing drops
to $0.50$ times the real value, and $26.7\,\%$ of generated crossings fall
inside the first percentile of the real nearest-neighbour distance, compared
with $1\,\%$ for real data and $0.65\,\%$ for the learned prior. Mixing
samples from the learned prior reduces replay in proportion to the prior
fraction, while eroding the AUC improvement in parallel (at $80\,\%$ prior,
the AUC rises to $0.548$ with $4.4\,\%$ near duplicates). The latent bank is
therefore provided only as an optional flag (\texttt{--latent-bank}), disabled
in our validated recipe, and users who enable it must accept that a fraction
of generated events closely reproduces training crossings.

\paragraph{Conditional independence of crossings within a shower}
Because MAGI draws each crossing independently, intra-shower correlations
among multiple crossings from the same primary are not preserved. In
primary-conditioned tests, crossings with $E>E_{\mathrm{prim}}$ are generated
at rates of $4.4\,\%$ for muon primaries and $11\,\%$ for photon primaries,
compared with $0.70\,\%$ and $0\,\%$ in the full simulation. Moreover, the
mean global direction cosine of real crossings depends on the crossing
multiplicity of the primary, shifting from $+0.12$ for single-crossing
primaries to $-0.28$ for primaries producing four to ten crossings, whereas
generated crossings carry no multiplicity dependence. Extreme showers
illustrate the same limit: a single cosmic-ray event can produce \num{1364}
crossings, $492$ of them clustered within a $\sim 1$\,mm spot along a common
direction; although this event represents only $0.013\,\%$ of the dataset, no
single-crossing generator can reproduce it. On IAPS Triple, this limitation is
not visible in muon coincidence classes at the current statistical precision:
counting dies with deposits above $6$\,keV in the sevenfold injection of
Section~\ref{sec:res-iaps} yields MAGI-to-reference ratios of $0.995$,
$1.003$, and $1.012$ for one, two, and three dies, each with an uncertainty of
$\pm2.4\,\%$ to $\pm5\,\%$ enclosing unity. The independence limitation is
therefore established on SRON XFDM cosmic rays and remains untested below the
$5\,\%$ level on IAPS Triple muons. Improving the prior cannot resolve it, as
intra-shower correlations require a shower-level generative model.

\paragraph{Direction not conditioned on position}
When direction is parameterised in the global frame without conditioning on
position, $13$--$15\,\%$ of generated crossings in primary-conditioned models
point outward from the sphere, requiring the redraw step included in the
released recipe (Section~\ref{sec:gen}). In diagnostic tests on
\emph{NewAthena}, a global-frame cVAE also produces an excess grazing tail
($2.9\,\%$ of crossings with $\mu<0.1$ versus $1.1\,\%$ in the real data),
along with marginal distortions of $+10$--$15\,\%$ at $u_r>0.5$, an excess at
$\mu<0.2$, and a $10$--$20\,\%$ deficit at intermediate $\mu$, yielding a
classifier AUC of $0.596\pm0.002$ and closures of $R=1.285\pm0.023$ on the
TES and $1.252\pm0.014$ on the CryoAC. Matching detector hits back to their
parent crossings rules out the grazing tail as the driver of the positive rate
excess: crossings with $\mu<0.1$ account for $3.4\,\%$ of the sample and
generate hits at only $0.4$ times the mean rate (removing them lowers the rate
by $1.4\,\%$), whereas crossings with $\mu>0.8$ produce $88\,\%$ of all TES
hits. Reweighting the generated sample to the real $\mu$ marginal reduces the
excess by roughly half, to $R=1.14$ on the TES and $1.11$ on the CryoAC; adding
$\log E$ and $u_r$ brings the ratios to $1.10$ and $1.08$, confirmed by
injecting a sample thinned to these three marginals ($R=1.09\pm0.03$ and
$1.09\pm0.02$). Roughly two thirds of the global-frame excess is therefore
explained by these three marginals (with $\mu$ as the leading contributor),
while the remaining third does not reside in the tested one--dimensional
marginals and its exact cause remains unestablished. Switching to the local
direction frame (Section~\ref{sec:res-athena}) brings the $\mu<0.1$ fraction
to $1.01$--$1.27$ times the real value ($1.08\,\%$) across all trained models
and achieves pooled closures of $R=1.10\pm0.04$ on the TES and $1.07\pm0.02$
on the CryoAC without marginal thinning. However, this grazing ratio does not
identify the outlier seed at $200$ epochs ($R=1.55$, grazing ratio $1.17$),
indicating that simple crossing-level checks do not yet reliably predict
detector-level closure.

\paragraph{Preprocessing and source-specific defects}
In the released v1.0.0 models, the quantile transformers were fitted using
the default subsample of $10^{4}$ rows, leaving real data at $3$ to $4$ times
the null deviation from a standard normal in transformed space, compared with
$0.9$ to $1.0$ when fitted on all rows. Replacing only the inverse transform
at generation reduces the per-bin RMS of $^{232}$Th from $3.5$ to $1.6$ in
$u_r$, from $2.5$ to $1.7$ in $u_v$, from $3.1$ to $1.7$ in $\phi_r$, and
from $5.1$ to $4.6$ in $\phi_v$, and that of $\mu$ in $\phi_r$ from $3.7$ to
$1.3$, with changes below $0.1$ for the other sources; patch v1.0.1 fits the
transformers on all rows. Nevertheless, re-injecting $5\times$ the crossings
of the refitted $^{232}$Th and $\mu$ models against the training-set cluster
run gives $R=0.89\pm0.05$ and $0.94\pm0.02$, statistically
indistinguishable from $0.88\pm0.05$ and $0.97\pm0.02$ for the released
models, so the $^{232}$Th deficit persists. The core validation results and
conclusions established for v1.0.0 remain valid for patch v1.0.1, which
refines these preprocessing steps without altering the overall model
behaviour.

The decay-chain models also exhibit source-specific defects on the SRON XFDM
setup: $^{232}$Th generates \num{722} crossings per $10^{6}$ above $2.7$\,MeV
against $21$ in the real sample, while the $2.6$--$4.0$\,MeV tail of
$^{226}$Ra is $3.7$ times too high and its $20$--$40$\,keV band reaches
$0.43$ of the real rate, which leaves the SRON XFDM closures at $R=1.19\pm0.19$ and $1.31\pm0.19$, with bands set by $70$ to $82$ reference events (Section~\ref{sec:SRON-XFDM}). On IAPS Triple, the $7\,\%$ deficit of the two chains has no
confirmed cause, although it coincides with the slightly higher per-bin RMS
residuals noted in Section~\ref{sec:res-iaps}. Two further defects affect all
models: the uncollided photon fraction reaches $36.9\,\%$ with the dedicated
component versus $53.2\,\%$ in the full simulation, showing that discrete
atomic features are currently handled only by adding components one by one;
and geometric marginals retain bin-scale deviations of $4$ to $5$ times the
statistical floor across models, whose origin remains unknown.

\paragraph{Tested and rejected patches}
Four candidate modeling modifications
were tested and rejected: per-line gate weights shifted an untouched control
line by $+27\,\%$; a continuum-polish stage produced no change above
$1.2\sigma$; conditioning the energy head on the sampled geometry with latent
dimension $d=12$ yielded an AUC of $0.657$ versus $0.663$; and conditional
spline flows for the geometry improved the AUC from $0.667$ to $0.634$ while
degrading real-data coverage at high classifier confidence by a factor of
$3.7$ to $7.7$. The last two comparisons were single runs evaluated on the
first $4\times10^{5}$ real crossings. Because replicated scores on random
subsets differ from that single-run protocol by about $0.007$ and our
resolution threshold is roughly $1\,\%$ (Section~\ref{sec:metrics}), the
$d=12$ difference represents no measurable change, while the spline-flow
result demonstrates that lowering classifier AUC does not guarantee better
coverage. Classifier AUC alone is therefore not a safe objective to optimise.

\paragraph{Outlook}
The three core architectural limitations share a single root: the cVAE models
each crossing as an independent draw mediated by a latent variable. Expressing
direction in the local frame mitigates the mismatch between position and
direction, although seed-to-seed variance persists on \emph{NewAthena}.
Removing the latent space via an autoregressive factorisation, conditioning
direction explicitly on position and energy, and modeling the crossings of a
single primary jointly directly address these structural limitations. These
changes are left to future work, where they will be benchmarked against the
v1.0.0 models on the same three validation setups.

\section{Conclusions}\label{sec:conclusions}
We have developed and distributed MAGI, a conditional variational autoencoder for generating
particle crossings on a closed surface in multi-stage particle simulations,
combining a spline-flow continuum head with line components at fixed physical
energies and a learned conditional prior. Injected into the \geant{} mass
models used for validation, generated crossings reproduce detector event 
rates at the level of $R=1.00\pm0.01$ and $R=1.01\pm0.02$,
while delivering statistical amplifications from $145$ to \num{12175} and
asymptotic speed-ups from $2.0$ to $247$ (net speed-ups up to $190$ at
$10^3$ times the training exposure). Agreement is less uniform in more
demanding regimes, where decay-chain models show a $7\,\%$ deficit (within
$95\,\%$ confidence intervals) and a multi-species high-energy proton dataset
shows a pooled excess of $10\,\%$ on one detector and $7\,\%$ on another,
with individual initialisations spanning $0.99$ to $1.55$. These effects
trace to prior--posterior mismatch, conditional independence of crossings from
the same primary, position--direction coupling, and initialisation variance
that neither weight averaging nor extended training removed. Addressing these
limitations through a latent-free autoregressive formulation, position- and
energy-conditioned directions, and joint shower-level modeling defines our
next development steps.

\section*{Software availability}
MAGI is an installable Python package (\texttt{import magi}) built on
Keras~3/TensorFlow and released under the GNU General Public License v3.0 at
\nolinkurl{github.com/francescomonastra/MAGI}. An earlier release v0.8.2 is
archived on Zenodo (\nolinkurl{10.5281/zenodo.22099175}), the first public
release v1.0.0 described in this article is archived on Zenodo
(\nolinkurl{10.5281/zenodo.24119082}), and patch v1.0.1 accompanying this
article adds full-sample quantile fitting and primary-energy sampling with
discrete lines while preserving the validated v1.0.0 results.
Each saved model bundles the network weights, a
configuration file with all architecture arguments, metadata (including $\chi$
and the sphere geometry), the training history, and the fitted quantile
transformers. A command-line script writes a \geant{}-readable source
file from a saved model, and the replicated classifier benchmark is provided as
a standalone utility.

\section*{CRediT authorship contribution statement}
\textbf{Francesco Monastra:} Conceptualization, Methodology, Software, Validation,
Formal analysis, Investigation, Data curation, Visualization, Writing (original draft). \textbf{Marco Pietrosanto, Giuseppe Angora, Francesco Fenu:} Conceptualization, Methodology, Writing (review \& editing). \textbf{Stefano Cavuoti:} Conceptualization, Methodology, Supervision, Administration, Writing (review \& editing). \textbf{Simone Lotti:} Conceptualization, Funding, Methodology, Administration, Supervision, Writing (review \& editing). \textbf{Matteo Perri:} Funding, Administration, Resources, Supervision, Writing (review \& editing).

\section*{Declaration of competing interest}
The authors declare that they have no known competing financial interests or
personal relationships that could have appeared to influence the work reported
in this paper.

\section*{Data availability}
The code of MAGI v1.0.0 and the five IAPS Triple models are on GitHub
(\texttt{francescomonastra/MAGI}) and Zenodo (\texttt{10.5281/zenodo.24119082}).
The training sets and reference \geant{} runs are
available from the corresponding author on request.

\section*{Declaration of generative AI and AI-assisted technologies in the
manuscript preparation process}
During the preparation of this work the authors used Claude (Anthropic) to
assist with drafting and editing the text, preparing the scripts that
generate the figures, and checking the consistency of the reported numbers
against the analysis records. After using this tool, the authors reviewed and
edited the content as needed and take full responsibility for the content of
the published article.

\section*{Acknowledgements}
We acknowledge financial support from the ASI-INAF agreement n. 2025-33-HH.0.

\bibliographystyle{elsarticle-num}
\bibliography{references}

@article{Agostinelli2003Geant4,
  author  = {Agostinelli, S. and others},
  title   = {{Geant4}---a simulation toolkit},
  journal = {Nuclear Instruments and Methods in Physics Research A},
  volume  = {506},
  number  = {3},
  pages   = {250--303},
  year    = {2003},
  doi     = {10.1016/S0168-9002(03)01368-8}
}

@article{Allison2006Geant4,
  author  = {Allison, J. and others},
  title   = {{Geant4} developments and applications},
  journal = {IEEE Transactions on Nuclear Science},
  volume  = {53},
  number  = {1},
  pages   = {270--278},
  year    = {2006},
  doi     = {10.1109/TNS.2006.869826}
}

@article{Allison2016Geant4,
  author  = {Allison, J. and others},
  title   = {Recent developments in {Geant4}},
  journal = {Nuclear Instruments and Methods in Physics Research A},
  volume  = {835},
  pages   = {186--225},
  year    = {2016},
  doi     = {10.1016/j.nima.2016.06.125}
}

@inproceedings{Kingma2014VAE,
  author        = {Kingma, Diederik P. and Welling, Max},
  title         = {Auto-Encoding Variational Bayes},
  booktitle     = {International Conference on Learning Representations (ICLR)},
  year          = {2014},
  eprint        = {1312.6114},
  archivePrefix = {arXiv},
  primaryClass  = {stat.ML},
  doi           = {10.48550/arXiv.1312.6114}
}

@inproceedings{Sohn2015CVAE,
  author    = {Sohn, Kihyuk and Lee, Honglak and Yan, Xinchen},
  title     = {Learning Structured Output Representation using Deep Conditional Generative Models},
  booktitle = {Advances in Neural Information Processing Systems (NeurIPS)},
  volume    = {28},
  year      = {2015}
}

@article{Papamakarios2021Flows,
  author  = {Papamakarios, George and Nalisnick, Eric and Rezende, Danilo J. and Mohamed, Shakir and Lakshminarayanan, Balaji},
  title   = {Normalizing Flows for Probabilistic Modeling and Inference},
  journal = {Journal of Machine Learning Research},
  volume  = {22},
  number  = {57},
  pages   = {1--64},
  year    = {2021}
}

@article{Paganini2018CaloGAN,
  author  = {Paganini, Michela and de Oliveira, Luke and Nachman, Benjamin},
  title   = {{CaloGAN}: Simulating 3D high energy particle showers in multilayer electromagnetic calorimeters with generative adversarial networks},
  journal = {Physical Review D},
  volume  = {97},
  number  = {1},
  pages   = {014021},
  year    = {2018},
  doi     = {10.1103/PhysRevD.97.014021}
}

@article{Krause2021CaloFlow,
  author        = {Krause, Claudius and Shih, David},
  title         = {Fast and accurate simulations of calorimeter showers with normalizing flows},
  journal       = {Physical Review D},
  volume        = {107},
  number        = {11},
  pages         = {113003},
  year          = {2023},
  doi           = {10.1103/PhysRevD.107.113003},
  eprint        = {2106.05285},
  archivePrefix = {arXiv}
}

@article{ATLAS2024PhotonShower,
  author  = {{ATLAS Collaboration}},
  title   = {Deep generative models for fast photon shower simulation in {ATLAS}},
  journal = {Computing and Software for Big Science},
  volume  = {8},
  pages   = {7},
  year    = {2024},
  doi     = {10.1007/s41781-023-00106-9}
}

@article{Hashemi2024Review,
  author        = {Hashemi, Baran and Krause, Claudius},
  title         = {Deep generative models for detector signature simulation: A taxonomic review},
  journal       = {Reviews in Physics},
  volume        = {12},
  pages         = {100092},
  year          = {2024},
  doi           = {10.1016/j.revip.2024.100092},
  eprint        = {2312.09597},
  archivePrefix = {arXiv}
}

@article{Giannelli2023CaloShowerGAN,
  author        = {Giannelli, Michele Faucci and Zhang, Rui},
  title         = {{CaloShowerGAN}, a Generative Adversarial Networks model for fast calorimeter shower simulation},
  journal       = {The European Physical Journal Plus},
  volume        = {139},
  pages         = {597},
  year          = {2024},
  doi           = {10.1140/epjp/s13360-024-05397-4},
  eprint        = {2309.06515},
  archivePrefix = {arXiv}
}

@article{Schmidt2022KDSource,
  author  = {Schmidt, N. S. and Abbate, O. I. and Prieto, Z. M. and Robledo, J. I. and M{\'a}rquez Dami{\'a}n, J. I. and M{\'a}rquez, A. A. and Dawidowski, J.},
  title   = {{KDSource}, a tool for the generation of {Monte Carlo} particle sources using kernel density estimation},
  journal = {Annals of Nuclear Energy},
  volume  = {177},
  pages   = {109309},
  year    = {2022},
  doi     = {10.1016/j.anucene.2022.109309}
}

@article{Kittelmann2017MCPL,
  author  = {Kittelmann, T. and Klinkby, E. and Knudsen, E. B. and Willendrup, P. and Cai, X. X. and Kanaki, K.},
  title   = {{Monte Carlo} Particle Lists: {MCPL}},
  journal = {Computer Physics Communications},
  volume  = {218},
  pages   = {17--42},
  year    = {2017},
  doi     = {10.1016/j.cpc.2017.04.012}
}

@article{Lotti2021XIFUBackground,
  author  = {Lotti, S. and others},
  title   = {Review of the Particle Background of the {Athena} {X-IFU} Instrument},
  journal = {The Astrophysical Journal},
  volume  = {909},
  number  = {2},
  pages   = {111},
  year    = {2021},
  doi     = {10.3847/1538-4357/abd94c}
}

@inproceedings{Lotti2026SPIE,
  author       = {Lotti, Simone and Monastra, Francesco and Gorla, Giacomo and D'Andrea, Matteo and Chrysaphi, Nicolina and Laurenza, Monica and Macculi, Claudio and Piro, Luigi},
  title        = {{NewAthena} {X-IFU} non-x-ray background: veto optimization and laboratory validation},
  booktitle    = {Space Telescopes and Instrumentation 2026: Ultraviolet to Gamma Ray},
  editor       = {Nikzad, Shouleh and Nakazawa, Kazuhiro and Feroci, Marco},
  volume       = {14146},
  pages        = {141462X},
  organization = {International Society for Optics and Photonics},
  publisher    = {SPIE},
  year         = {2026},
  doi          = {10.1117/12.3104565}
}

@article{Vaccaro2023,
  author  = {Vaccaro, D. and Gottardi, L. and Akamatsu, H. and {van der Kuur}, J. and Nagayoshi, K. and Taralli, E. and {de Wit}, M. and Ravensberg, K. and Gao, J. R. and {den Herder}, J. W. A.},
  title   = {Background rates of x-ray transition-edge sensor micro-calorimeters under a frequency domain multiplexing readout for solar axion-like particles' detection},
  journal = {Review of Scientific Instruments},
  volume  = {94},
  number  = {4},
  pages   = {043104},
  year    = {2023},
  doi     = {10.1063/5.0142367}
}

@article{Barret2023XIFU,
       author = {{Barret}, Didier and {Albouys}, Vincent and {Herder}, Jan-Willem den and {Piro}, Luigi and {Cappi}, Massimo and {Huovelin}, Juhani and {Kelley}, Richard and {Mas-Hesse}, J. Miguel and {Paltani}, St{\'e}phane and {Rauw}, Gregor and et al.},
        title = "{The Athena X-ray Integral Field Unit: a consolidated design for the system requirement review of the preliminary definition phase}",
      journal = {Experimental Astronomy},
         year = 2023,
        month = apr,
       volume = {55},
       number = {2},
        pages = {373-426},
          doi = {10.1007/s10686-022-09880-7},
archivePrefix = {arXiv},
       eprint = {2208.14562},
 primaryClass = {astro-ph.IM},
       adsurl = {https://scixplorer.org/abs/2023ExA....55..373B}
}

@inproceedings{Durkan2019NeuralSplineFlows,
  author        = {Durkan, Conor and Bekasov, Artur and Murray, Iain and Papamakarios, George},
  title         = {Neural Spline Flows},
  booktitle     = {Advances in Neural Information Processing Systems (NeurIPS)},
  volume        = {32},
  year          = {2019},
  eprint        = {1906.04032},
  archivePrefix = {arXiv},
  primaryClass  = {stat.ML},
  doi           = {10.48550/arXiv.1906.04032}
}

@inproceedings{Dinh2017RealNVP,
  author        = {Dinh, Laurent and Sohl-Dickstein, Jascha and Bengio, Samy},
  title         = {Density Estimation using Real {NVP}},
  booktitle     = {International Conference on Learning Representations (ICLR)},
  year          = {2017},
  eprint        = {1605.08803},
  archivePrefix = {arXiv},
  primaryClass  = {cs.LG},
  doi           = {10.48550/arXiv.1605.08803}
}

@inproceedings{Tomczak2018VampPrior,
  author        = {Tomczak, Jakub M. and Welling, Max},
  title         = {{VAE} with a {VampPrior}},
  booktitle     = {International Conference on Artificial Intelligence and Statistics (AISTATS)},
  year          = {2018},
  eprint        = {1705.07120},
  archivePrefix = {arXiv},
  primaryClass  = {cs.LG},
  doi           = {10.48550/arXiv.1705.07120}
}

@inproceedings{Lin2017FocalLoss,
  author        = {Lin, Tsung-Yi and Goyal, Priya and Girshick, Ross and He, Kaiming and Doll{\'a}r, Piotr},
  title         = {Focal Loss for Dense Object Detection},
  booktitle     = {IEEE International Conference on Computer Vision (ICCV)},
  pages         = {2999--3007},
  year          = {2017},
  eprint        = {1708.02002},
  archivePrefix = {arXiv},
  primaryClass  = {cs.CV},
  doi           = {10.1109/ICCV.2017.324}
}

@inproceedings{Kingma2015Adam,
  author        = {Kingma, Diederik P. and Ba, Jimmy},
  title         = {Adam: A Method for Stochastic Optimization},
  booktitle     = {International Conference on Learning Representations (ICLR)},
  year          = {2015},
  eprint        = {1412.6980},
  archivePrefix = {arXiv},
  primaryClass  = {cs.LG},
  doi           = {10.48550/arXiv.1412.6980}
}

@techreport{Perkins1991EADL,
  author      = {Perkins, S. T. and Cullen, D. E. and Chen, M. H. and Hubbell, J. H. and Rathkopf, J. and Scofield, J.},
  title       = {Tables and Graphs of Atomic Subshell and Relaxation Data Derived from the {LLNL} Evaluated Atomic Data Library ({EADL}), {Z} = 1--100},
  institution = {Lawrence Livermore National Laboratory},
  number      = {UCRL-50400, Vol.~30},
  year        = {1991},
  doi         = {10.2172/10121422}
}

@misc{Monastra2026ML4ASTRO3,
  author        = {Monastra, Francesco and Pietrosanto, Marco and Angora, Giuseppe and Cavuoti, Stefano and Fenu, Francesco and Lotti, Simone and Perri, Matteo},
  title         = {{MAGI} ({Multivariate Autoencoder for particle Generative Inference}): a generative {Machine Learning} framework for accelerated multi-stage particle simulations},
  year          = {2026},
  eprint        = {2611.14710},
  archivePrefix = {arXiv},
  primaryClass  = {astro-ph.IM},
  doi           = {10.48550/arXiv.2611.14710},
  note          = {Proceedings of {ML4ASTRO3}}
}

\end{document}